\documentclass[aps,prd,onecolumn,amsmath,amssymb]{revtex4-2}
\pdfoutput=1

\usepackage[utf8]{inputenc}
\usepackage{bm}
\usepackage{orcidlink}
\usepackage{graphicx}

\newcommand{\be}{\begin{equation}}
\newcommand{\en}{\end{equation}}
\newcommand{\bea}{\begin{eqnarray}}
\newcommand{\ena}{\end{eqnarray}}
\begin{document}

\title{Creation of an Expanding Universe from an Oscillating State in Quantum Cosmology}
\author{Pedro Labra{\~n}a \orcidlink{0000-0002-6390-8580}}
\email{plabrana@ubiobio.cl}
\affiliation{Departamento de F\'{i}sica, Universidad del B\'{i}o-B\'{i}o, Casilla 5-C, Concepci\'on, Chile and\\
Centro de Ciencias Exactas, Universidad del B\'{i}o-B\'{i}o, Casilla 447, Chill\'an, Chile.}
\author{Paulo Medero}
\email{paulo.medero2301@alumnos.ubiobio.cl}
\affiliation{Departamento de F\'{i}sica, Universidad del B\'{i}o-B\'{i}o, Casilla 5-C, Concepci\'on, Chile.}

\begin{abstract}
We study an emergent universe model in which a closed Friedmann--Robertson--Walker cosmology, dominated by a tachyonic field together with a Casimir energy density, originates from a pre-existing oscillating state. The Casimir term shifts the minisuperspace potential by a constant, so that the scale factor is confined to a classically allowed region of
strictly positive size, bounded by two potential barriers, in which it oscillates
about the Einstein static configuration. Quantizing the model by means of the Wheeler--DeWitt
equation, we construct the wave function of the universe analytically in each
region using the WKB approximation and Airy functions, and verify it against a
direct numerical integration. We show that there is a non-zero probability for
the universe to escape its confinement by quantum tunneling into an expanding
phase. Treating the collapse towards $a = 0$ through the inner barrier as a
competing decay channel, we compare it with the escape into expansion and find
that the latter dominates on an open region of parameter space,
which we propose as a viability condition for the scenario. The condition bounds
the Casimir strength from below by the square of the size of the configuration.
Imposing on the wave function the condition that it decay as $a \to 0$, with no
flux into the origin, yields a quantization condition on the overall scale of the
configuration. The confined state is thus not stationary but a long-lived resonance.
\end{abstract}
\maketitle

\section{Introduction}
\label{sec:intro}

Whether the Universe had a beginning, and how to describe its earliest moments, is among the most fundamental questions in cosmology.
General results on spacetime singularities indicate that, under broad assumptions, an expanding universe is geodesically
past-incomplete \cite{Borde:2001nh} and can be traced back to an initial
singularity \cite{Hawking:1966wvn}, where the very notions of space, time and
matter cease to make sense. 
The inflationary paradigm
\cite{Linde:1983mx, Guth:1999rh} elegantly accounts for the large-scale
properties of the observable Universe, yet it does not by itself remove this
singular boundary of spacetime. 

A natural strategy to avoid the initial singularity is to regard the birth of
the Universe as a quantum-mechanical process. In canonical quantum cosmology,
the quantization of the Hamiltonian constraint of general relativity leads to
the Wheeler--DeWitt (WDW) equation \cite{PhysRev.160.1113}, whose solution ---the
wave function of the Universe $\Psi$--- is defined on superspace and, after
reduction to a minisuperspace spanned by the scale factor $a$ of a closed FRW
geometry and a few matter degrees of freedom, obeys a one-dimensional
Schr\"odinger-like equation governed by an effective potential $U(a)$. A
characteristic feature of the theory is that this equation is not accompanied by
externally prescribed initial data; rather, a boundary condition on $\Psi$ must
be adopted as a separate physical input that encodes the initial state of the
Universe. 
The two most influential prescriptions are the no-boundary proposal of
Hartle and Hawking \cite{Hartle:1983ai} and the tunneling proposal of Vilenkin
\cite{Vilenkin1982CreationOU, Vilenkin:1984dy, Vilenkin:1987kf} (see also
\cite{Atkatz:1981tk}). In neither does a classical spacetime exist prior to the
birth of the Universe. In the tunneling proposal a closed universe is created
``from nothing'': starting from $a = 0$, it tunnels through the barrier of
$U(a)$ and nucleates with a finite radius at the classical turning point, from
which it expands classically. The no-boundary wave function instead describes a
regular Euclidean geometry with no boundary, and selects the opposite branch
under the barrier. Which of these boundary conditions is the correct one
has been the subject of a long-standing debate.

A conceptually different route to a non-singular past, usually formulated in the closed
($k=+1$) sector, is the emergent universe
scenario \cite{Ellis:2002we, Ellis:2003qz, Mulryne:2005ef}. There the closed
Universe is past-eternal, resting for an indefinitely long time in a static
Einstein state of finite radius before evolving towards an expanding phase, so
that the singular ``beginning of size'' is replaced by a finite, non-zero seed.
Nonsingular and geodesically complete Friedmann--Robertson--Walker cosmologies, and in particular the role of positive spatial curvature in making them possible, have accordingly received renewed attention \cite{Lesnefsky:2022fen, Geshnizjani:2023hyd, Kinney:2023urn, Easson:2024uxe, Easson:2024vpp, Moghtaderi:2025cns, Ferreira:2025zsy, Burwig:2025hrr, Kinney:2026gcs, Easson:2026ret, Burwig:2026fsy}.
Because the Einstein static solution is unstable in general relativity, much work has
gone into frameworks that render it stable ---modified gravity, braneworlds,
scale invariance and quantum-gravity corrections among them---
\cite{Mukherjee:2005zt, Mukherjee:2006ds, delCampo:2007mp, Banerjee:2007qi,
Banerjee:2007sg, Paul:2009csp, delCampo:2009kp, Wu:2009ah, Paul:2010jb,
Paul:2011nw, Labrana:2011np, Chattopadhyay:2011fp, Liu:2012ww, Cai:2012yf,
Chakraborty:2014ora, Alesci:2016xqa, Labrana:2018bkw, Labrana:2021zyy,
Bengochea:2021jvt, Bhuyan:2024xnl, Shabani:2024ler, delCampo:2010kf, delCampo:2011mq,
Guendelman:2013dka, Guendelman:2014bva, Guendelman:2015uca, delCampo:2015yfa,
Guendelman:2023jsk}, and into the observational signatures such a phase would
leave \cite{Labrana:2013oca, Rios:2016trs, Labrana:2016jmm, Martineau:2018isp,
Huang:2022mxj, Palermo:2022dim, Huang:2022hye, Huang:2023qst, Huang:2026dlm}.
Classical stability is not the end of the matter: the static state can still
collapse by quantum tunneling \cite{Mithani:2011en, Mithani:2014jva}, and it is
here that a Casimir-type contribution has been found to help, stabilizing such
oscillating configurations against quantum decay \cite{Mithani:2014toa}.

The tachyon field $\phi$ arises in string theory as the field describing the
decay of an unstable D-brane \cite{Sen:2002nu, Sen_2002}, and has been widely
studied as a cosmological fluid, from inflation to dark energy
\cite{Gibbons:2002md, Feinstein:2002aj, Fairbairn:2002yp, Frolov:2002rr,
Bagla:2002yn, Balart:2007je, delCampo:2008mb}. Its Born--Infeld dynamics gives
an equation of state that interpolates between $p = -\rho$ when
$\dot\phi \to 0$ and $p = 0$ when $\dot\phi^2 \to 1$
\cite{Padmanabhan_2002, Balart_2007}. On its own, however, it does not prevent
the classical collapse of a closed universe towards $a = 0$. The Casimir energy, in turn, arises naturally as the vacuum energy of the quantum fields living on compact spatial sections, and can provide a mechanism that prevents this collapse. It was introduced in this role by Graham \emph{et al.}
\cite{Graham:2011nb, Graham:2014pca} to stabilize the simple harmonic universe,
and analysed by Mithani and Vilenkin \cite{Mithani:2014toa}; its role in quantum
cosmology has also been studied more generally
\cite{Fischetti:1979ue, Barvinsky:2006tu}. More recently, Guth
and Vilenkin have examined the quantum creation of a toroidal universe
including Casimir energy and found that the resulting instantons are singular, so
that the corresponding universes originate in a state of infinite energy and
cannot be regarded as created from nothing \cite{Guth:2025tor}. As we shall see,
the same feature appears here in a different form and with a different outcome:
the Casimir term makes the origin inaccessible, and the universe is created not
from nothing but from a pre-existing oscillating state.

In this work we study the quantum creation of an expanding universe that
originates not from nothing, but from a pre-existing classical state that oscillates about an Einstein static
configuration. We consider a closed
FRW cosmology dominated by a tachyonic field together with a Casimir energy
density. The tachyon field generates a potential well and an outer barrier in
the effective potential $U(a)$, while the Casimir term contributes an inner
barrier that prevents the universe from collapsing to $a = 0$; as a result, the
scale factor is confined to a classically allowed region of strictly positive
size, bounded by two barriers, in which it oscillates about the Einstein static
configuration of the model, the static solution itself being the limiting case in
which that region contracts to a point. Quantizing this minisuperspace model by means of the WDW equation, we
construct the wave function of the Universe analytically in each region, using
the WKB approximation and Airy functions, and corroborate it through a numerical
integration of the WDW equation. We then show that there exists a finite,
non-zero probability for the Universe to escape its confinement by quantum
tunneling into an expanding phase, and we analyze how this picture depends on the
boundary conditions imposed on $\Psi$. We also compare this transition with the
competing decay towards $a = 0$, treating the origin as an open decay channel,
and find that the escape into the expanding branch dominates on an open region of
parameter space, which we adopt as a viability condition; imposing in addition that the wave function decay towards the origin quantizes the overall scale of the configuration. A related scenario, formulated within a scale-invariant two-measure theory, is studied in Ref.~\cite{Guendelman:2026tis}.

The paper is organized as follows. Sections~\ref{sec:eqs}
and~\ref{sec:constant} set up the cosmological equations for a closed FRW
universe dominated by a tachyonic field and derive the Wheeler--DeWitt equation
for a constant tachyon potential. Section~\ref{sec:casimir} adds the Casimir
energy and constructs the effective potential $U(a)$, whose two-barrier
structure confines the scale factor. Sections~\ref{sec:wkb}
and~\ref{sec:equal} compute the tunneling probability in the WKB approximation,
in general and then analytically for barriers of equal height, and
Sec.~\ref{sec:channels} compares this transition with the competing decay
towards $a = 0$. Section~\ref{sec:airy} constructs the wave function in analytic
form and compares it with a numerical solution; Secs.~\ref{sec:bc4}
and~\ref{sec:bc1} analyze the boundary conditions imposed on $\Psi$, and
Sec.~\ref{sec:lifetime} converts the decay width into a lifetime.
Section~\ref{sec:conclusions} collects our conclusions, and an appendix
justifies the bidirectional use of the WKB--Airy connection formulas.

\section{Cosmological Equations in the Tachyon Model}
\label{sec:eqs}

The action of the model is \cite{Padmanabhan_2002,Sen_2002, Sen:2002nu, Balart_2007}
\begin{equation}
\mathcal{I} = \mathcal{I}_{\text{grav}} + \mathcal{I}_{\text{tach}}
= \int d^4x \, \sqrt{-g} \left[\frac{R}{2\kappa} - V(\phi)\sqrt{1 - \dot{\phi}^2} \right] ,
\label{eq:accion}
\end{equation}
with $\kappa = 8\pi G$, where the energy density $\rho$ and the pressure $p$ of
the tachyon field are
\begin{equation}
\rho = \frac{V(\phi)}{\sqrt{1-\dot{\phi}^2}} ,
\label{eq:den}
\end{equation}
and
\begin{equation}
p = -V(\phi) \sqrt{1-\dot{\phi}^2} ,
\label{eq:pre}
\end{equation}
respectively \cite{Padmanabhan_2002}.

The Friedmann--Lema\^itre--Robertson--Walker metric is described by
\begin{equation}
ds^2 = dt^2 - a(t)^2 \, d\Omega_K^2 \, ,
\label{eq:metrica}
\end{equation}
where $a(t)$ is the scale factor, $t$ is cosmic time, and $d\Omega_K^2$ is the
spatial line element of the homogeneity hypersurfaces, which can be a
three-sphere, a three-plane or a three-hyperboloid for $K = 1, 0, -1$,
respectively. Throughout this work we restrict ourselves to the closed case
$K = 1$. Inserting the metric~(\ref{eq:metrica}) into the
action~(\ref{eq:accion}) we obtain the field equations
\begin{equation}
\left(\frac{\dot{a}}{a}\right)^2
= -\frac{1}{a^2} + \frac{\kappa}{3}\,\frac{V(\phi)}{\sqrt{1-\dot{\phi}^2}} \, ,
\label{eq:friedmann}
\end{equation}
\begin{equation}
\frac{\ddot{a}}{a} = -\frac{\kappa}{6}(\rho + 3 p)
= \frac{\kappa}{3}\,\frac{V(\phi)}{\sqrt{1-\dot{\phi}^2}}
\left( 1-\frac{3}{2}\,\dot{\phi}^2 \right) ,
\label{eq:ec2}
\end{equation}
\begin{equation}
\frac{\ddot{\phi}}{1-\dot{\phi}^2}
= -3\,\frac{\dot{a}}{a}\,\dot{\phi}
- \frac{1}{V(\phi)}\, \frac{d V(\phi)}{d\phi} \, .
\label{eq:ec3}
\end{equation}
Dots denote derivatives with respect to cosmic time $t$. For convenience we use
natural units, $c = \hbar = 1$.

\section{Case of a Constant Tachyon Potential}
\label{sec:constant}

We now specialize Eq.~(\ref{eq:ec3}) to a constant potential, $V = V_0$
\cite{Balart_2007}, so that
\begin{equation}
\frac{\ddot{\phi}}{1-\dot{\phi}^{2}} + 3 \frac{\dot{a}}{a} \dot{\phi} = 0 \, .
\end{equation}
This equation can be integrated once, giving
\begin{equation}
\dot{\phi}^{2} = \frac{1}{1 + C^2 a^{6}} \, ,
\qquad
C = \frac{\sqrt{1 - \dot{\phi}_{\star}^{2}}}{\dot{\phi}_{\star}\, a_{\star}^{3}} \, ,
\label{eq:constanteC}
\end{equation}
where $\dot\phi_\star$ and $a_\star$ are the values of $\dot\phi$ and $a$ at some
reference time. The energy density can then be expressed entirely in terms of
the scale factor,
\begin{equation}
\rho(a) = \frac{V_0}{C a^{3}} \sqrt{1 + C^{2} a^{6}} \, .
\label{eq:rho-tach}
\end{equation}
Note that $\rho \to V_0$ for $C a^3 \gg 1$ (cosmological-constant regime) and
$\rho \propto a^{-3}$ for $C a^3 \ll 1$ (dust-like regime), which is the
standard behaviour of a tachyon with constant potential.

\subsection{Minisuperspace Hamiltonian and Wheeler--DeWitt equation}
\label{sec:hamiltonian}

Inserting the FRW ansatz into the action~(\ref{eq:accion}) and integrating over
the spatial three-sphere, the Lagrangian of the reduced system reads
\begin{equation}
L = \pi^2 \left[ \frac{6}{\kappa} \left(a - \dot{a}^2 a\right)
- 2a^3 V_0 \sqrt{1 - \dot{\phi}^2} \right] ,
\end{equation}
with canonical momenta
\begin{equation}
P_\phi = \frac{\partial L}{\partial \dot{\phi}}
= \frac{2\pi^2 a^3 V_0 \dot{\phi}}{\sqrt{1-\dot{\phi}^2}} \, ,
\qquad
P_a = \frac{\partial L}{\partial \dot{a}}
= -\frac{12 \pi^2 \dot{a}\, a}{\kappa} \, .
\end{equation}
Since $V = V_0$ is constant, $\phi$ does not appear in $L$ and $P_\phi$ is a
constant of motion. Performing the Legendre transformation, the Hamiltonian
becomes
\begin{equation}
H = -\frac{\kappa}{24 \pi^2 a} \left[ P_a^2
+ \left( \frac{12 \pi^2}{\kappa} \right)^{2} a^2
\left( 1 - \frac{\kappa V_0}{3C} \, \frac{\sqrt{1 + C^2 a^6}}{a} \right) \right] ,
\label{eq:hamiltonian}
\end{equation}
where the constant appearing here,
\begin{equation}
C = \frac{2 \pi^2 V_0}{P_\phi} \, ,
\end{equation}
coincides with the constant defined in Eq.~(\ref{eq:constanteC}), as can be
verified by substituting $P_\phi$. Defining the minisuperspace potential
\begin{equation}
U(a) = \left( \frac{12 \pi^2}{\kappa} \right)^{2} a^2
\left( 1 - \frac{\kappa V_0}{3C} \, \frac{\sqrt{1 + C^2 a^6}}{a} \right) ,
\label{eq:U-tach}
\end{equation}
the Hamiltonian takes the compact form
\begin{equation}
H = -\frac{\kappa}{24 \pi^2 a} \left[ P_a^2 + U(a) \right] .
\end{equation}
Imposing the Hamiltonian constraint $H = 0$ and promoting $P_a$ to an operator,
\begin{equation}
P_a = -i \frac{\partial}{\partial a}
\quad \Longrightarrow \quad
P_a^2 = -\frac{\partial^2}{\partial a^2} \, ,
\end{equation}
we obtain the Wheeler--DeWitt equation
\begin{equation}
\left[ \frac{\partial^2}{\partial a^2} - U(a) \right] \Psi(a) = 0 \, .
\label{eq:wdw}
\end{equation}
Here we have adopted the simplest ordering of $a$ and $P_a$ in the Hamiltonian;
different choices amount to adding terms that are subleading in the semiclassical
regime and do not modify the conclusions below. The canonical quantization of
tachyonic and, more generally, $k$-essence cosmologies has also been addressed from a different perspective in Ref.~\cite{Lueiza-Colipi:2026yvl}, by means of the Dirac--Bergmann algorithm.

Equation~(\ref{eq:wdw}) has the form of a zero-energy Schr\"odinger equation, so
that regions with $U(a) < 0$ are classically allowed (oscillatory $\Psi$) and
regions with $U(a) > 0$ are classically forbidden (exponential $\Psi$). It is
therefore convenient to introduce
\begin{equation}
P(a) = \sqrt{-U(a)} \, ,
\label{eq:P-def}
\end{equation}
so that $|P(a)| = \sqrt{-U(a)}$ is real in the allowed regions and
$|P(a)| = \sqrt{U(a)}$ under the barriers.

\begin{figure}[h]
    \centering
    \includegraphics[width=0.7\linewidth]{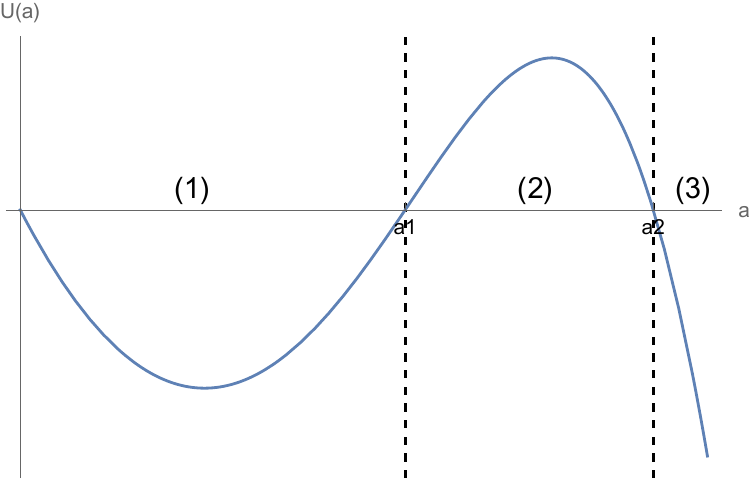}
    \caption{Effective minisuperspace potential of the tachyon field,
    Eq.~(\ref{eq:U-tach}). In the presence of the tachyon field alone the
    potential vanishes at $a = 0$ and subsequently develops a well followed by a
    barrier. Here $C = 0.00013$ and $V_0 = 0.005$, in units $\kappa = 1$,
    which give $a_1 = 13.45$ and $a_2 = 22.11$.}
    \label{fig:tachyon-potential}
\end{figure}

The potential~(\ref{eq:U-tach}) is shown in
Fig.~\ref{fig:tachyon-potential}. For small $a$ one has $U \to 0$, so that the
origin is not protected by any barrier; the potential then develops a well
(classically allowed region) followed by a barrier, beyond which the universe can
expand freely.

\section{Effective Potential from the Tachyon Field and Casimir Energy}
\label{sec:casimir}

The Hamiltonian constraint $H = 0$ of Eq.~(\ref{eq:hamiltonian}) is the
Wheeler--DeWitt form of the Friedmann equation $\dot a^2/a^2 + 1/a^2 = \kappa
\rho/3$, so that for any energy density depending on the scale factor alone it
fixes the minisuperspace potential to be
\begin{equation}
U(a) = \left(\frac{12 \pi^2}{\kappa}\right)^{2} a^{2}
\left(1 - \frac{\kappa}{3}\, a^{2} \rho(a) \right) .
\label{eq:U-general}
\end{equation}
Substituting the tachyon density~(\ref{eq:rho-tach}) into
Eq.~(\ref{eq:U-general}) returns the potential~(\ref{eq:U-tach}) derived above
from the reduced Lagrangian, which fixes the correspondence between the two
routes; any additional source may then be included through its density $\rho(a)$
alone. This is the natural way to incorporate the Casimir energy, which enters
the model not as an extra dynamical degree of freedom with its own action---and
hence with no conjugate momentum to be Legendre transformed---but as an effective
vacuum energy density of fields already integrated out; its measured
counterpart in the laboratory is the ordinary Casimir effect
\cite{Casimir1948, Lamoreaux1997, Mohideen1998} (see also
\cite{Fischetti:1979ue, Barvinsky:2006tu}). Its sign depends on the field
content: it is positive for conformally coupled fields on $S^3$, but becomes
negative for scalar fields with small mass and weak coupling to the curvature,
the massless minimally coupled scalar being the simplest example
\cite{Herdeiro:2005zj}. Following Graham \emph{et al.}
\cite{Graham:2011nb, Graham:2014pca}, we assume a content of quantum fields for
which $\rho_{\rm cas} < 0$, and adopt the form $\rho_{\rm cas} = -D/a^4$ used
in that literature \cite{Mithani:2014toa}. The total energy density is then
\begin{equation}
\rho(a) = \rho_{\rm tach}(a) + \rho_{\rm cas}(a)
= \frac{V_0}{C a^3}\sqrt{1 + C^2 a^6} - \frac{D}{a^4} \, ,
\qquad D > 0 \, ,
\label{eq:rho-total}
\end{equation}
and Eq.~(\ref{eq:U-general}) gives the effective potential
\begin{equation}
U(a) = \left( \frac{12 \pi^2}{\kappa} \right)^{2} a^2
\left( 1 - \frac{\kappa V_0}{3C} \, \frac{\sqrt{1 + C^2 a^6}}{a}
+ \frac{\kappa D}{3 a^2} \right) .
\label{eq:U-full}
\end{equation}

It is worth isolating the role played by the Casimir term. Substituting
$\rho_{\rm cas} = -D/a^4$ into Eq.~(\ref{eq:U-general}) gives
\begin{equation}
U_{\rm cas} = \left(\frac{12\pi^2}{\kappa}\right)^{2} a^2 \, \frac{\kappa D}{3 a^2}
= \frac{48 \pi^4 D}{\kappa} \, ,
\label{eq:U-cas}
\end{equation}
which is a \emph{constant}, independent of $a$. The effect of the Casimir energy
on the minisuperspace potential is therefore a rigid upward shift,
\begin{equation}
U(a) = U_{\rm tach}(a) + \frac{48 \pi^4 D}{\kappa} \, .
\label{eq:U-shift}
\end{equation}
Three consequences follow immediately, and they organize the rest of the paper.
(i) Since $U_{\rm tach}(a) \to 0$ as $a \to 0$, the shifted potential satisfies
$U(0) = 48\pi^4 D/\kappa > 0$: a new classically forbidden region appears next to
the origin, so that $a = 0$ becomes inaccessible and the collapse of the universe
to zero size is classically forbidden. (ii) The shift does not move the extrema
of the potential, so the location of the static configuration is controlled by
the tachyon parameters alone, while $D$ only sets the height of the potential.
(iii) The height of the inner barrier, $U(0) = 48\pi^4 D/\kappa$, is set by the
Casimir strength alone, whereas the height of the outer barrier also depends on
the tachyon parameters through the maximum of $U_{\rm tach}$. The two barriers
therefore differ in height in general; they coincide only for a special tuning of
the tachyon parameters, the case analyzed in Sec.~\ref{sec:equal}.

It is useful to record under which conditions the four-region structure exists at
all. Writing $W(a) \equiv U(a) / (12\pi^2/\kappa)^2$, Eq.~(\ref{eq:U-shift})
becomes
\begin{equation}
W(a) = W_{\rm tach}(a) + \frac{\kappa D}{3} \, ,
\qquad
W_{\rm tach}(a) = a^2 - \frac{\kappa V_0}{3C}\, a \sqrt{1 + C^2 a^6} \, ,
\label{eq:W-def}
\end{equation}
so that the Casimir energy enters only through the constant $\kappa D/3$. Since
$W_{\rm tach}(0) = 0$ and $W_{\rm tach} \to -\infty$ as $a \to \infty$, the
four-region structure requires the constant shift to raise the local maximum of
$W_{\rm tach}$ to or above the axis while leaving its local minimum at or below
it,
\begin{equation}
- W_{\rm tach}(a_{\rm max}) \; \leq \; \frac{\kappa D}{3} \; \leq \;
- W_{\rm tach}(a_{\rm min}) \, ,
\label{eq:existence}
\end{equation}
where $a_{\rm min}$ and $a_{\rm max}$ denote respectively the local minimum and
the local maximum of $W_{\rm tach}$. If the shift is too small the outer barrier
stays submerged and only regions~(1) and~(2) survive, the universe expanding
without obstruction; if it is too large the whole potential is lifted above the
axis, the well disappears and no classically allowed configuration exists at all.

\begin{figure}[h]
    \begin{center}
    \includegraphics[width=0.7\linewidth]{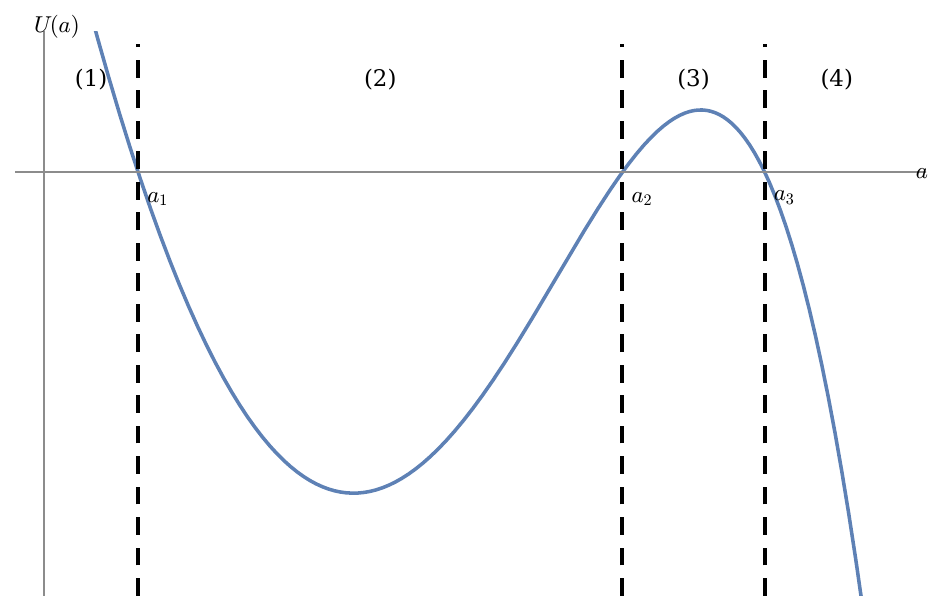}
    \caption{Effective potential~(\ref{eq:U-full}) including the Casimir energy.
    Compared with Fig.~\ref{fig:tachyon-potential}, the rigid upward shift
    (\ref{eq:U-shift}) opens a new classically forbidden region~(1) close to the
    origin, so that the universe can no longer reach $a = 0$. Here
    $C = 0.00126$, $V_0 = 0.0277$ and $D = 21$, in units $\kappa = 1$, which
    give $a_1 = 1.13$, $a_2 = 6.95$ and $a_3 = 8.66$.}
    \label{fig:potential-casimir}
    \end{center}
\end{figure}

The lower bound in Eq.~(\ref{eq:existence}) is empty, i.e.\ satisfied for any
$D > 0$, precisely when the tachyon potential already develops a barrier of its
own, $W_{\rm tach}(a_{\rm max}) \geq 0$. A short computation gives for this the
closed-form criterion
\begin{equation}
V_0 \; \leq \; \frac{\sqrt{3}}{\kappa} \left(2 C^2\right)^{1/3}
\; = \; \frac{\sqrt{3}}{\kappa\, a_0^2} \, ,
\qquad
a_0 \equiv \left(2 C^2\right)^{-1/6} ,
\label{eq:V0-bound}
\end{equation}
which is the situation illustrated in Fig.~\ref{fig:tachyon-potential}. Saturating
the bound, the maximum of $W_{\rm tach}$ becomes degenerate and just touches the
axis at $a = a_0$, the tuned configuration treated analytically in
Sec.~\ref{sec:equal}. For $V_0$
above the bound the tachyon barrier is submerged and a minimum amount of Casimir
energy is needed to raise it back above the axis; this is the regime of
Fig.~\ref{fig:potential-casimir}.

It is worth noting that $a_0$, which will be used throughout as the natural unit
of length, sets the scale of the outer barrier: its maximum sits at a value of
$a$ of order $a_0$, the ratio being fixed by that of $V_0$ to the
bound~(\ref{eq:V0-bound}) alone, and equal to unity when the bound is saturated.
This position does not move when the Casimir term is switched on, since the
shift~(\ref{eq:U-shift}) is constant.

The resulting potential is displayed in Fig.~\ref{fig:potential-casimir}. It
divides the minisuperspace into four regions, which we shall refer to
consistently throughout this work:
\begin{itemize}
\item[(1)] $0 < a < a_1$: inner barrier, $U > 0$ (classically forbidden);
\item[(2)] $a_1 < a < a_2$: potential well, $U < 0$ (classically allowed), where
the scale factor oscillates about the Einstein static configuration;
\item[(3)] $a_2 < a < a_3$: outer barrier, $U > 0$ (classically forbidden);
\item[(4)] $a_3 < a$: expanding branch, $U < 0$ (classically allowed).
\end{itemize}
Classically, a universe placed in region~(2) remains trapped there forever,
oscillating between the two turning points $a_1$ and $a_2$: this is the emergent
universe configuration. Quantum mechanically, however, it can tunnel through the
outer barrier~(3) and emerge into the expanding region~(4).

Substituting into Eq.~(\ref{eq:wdw}) the full effective
potential~(\ref{eq:U-full}) derived above, with its four-region structure, gives
the Wheeler--DeWitt equation of the model,
\begin{equation}
\left[ \frac{\partial^2}{\partial a^2}
- \left( \frac{12\pi^2}{\kappa} \right)^{2} a^2
\left( 1 - \frac{\kappa}{3} \frac{V_0}{aC} \sqrt{1 + C^2 a^6}
+ \frac{\kappa}{3} \frac{D}{a^2} \right) \right] \Psi(a) = 0 \, .
\label{eq:wdw-full}
\end{equation}
This is the equation whose solutions we construct, analytically and numerically,
in the remainder of the paper.

\section{Tunneling Probability in the WKB Approximation}
\label{sec:wkb}

To estimate the probability that the universe leaves the confined oscillating
state and enters the expanding region, we consider the tunneling amplitude through the
outer barrier, i.e.\ between the turning points $a = a_2$ and $a = a_3$, which
mark the beginning and the end of region~(3). Following
Ref.~\cite{Vilenkin:1987kf}, the tunneling probability $\mathcal{P}$ is given by
the squared modulus of that amplitude,
\begin{equation}
\mathcal{P} \sim \exp\left[-2 S\right] ,
\label{eq:prob-P}
\end{equation}
with
\begin{equation}
S = \int_{a_2}^{a_3} |P(x)|\, dx \, ,
\qquad |P(x)| = \sqrt{U(x)} \ \ \text{for } U > 0 \, ,
\label{eq:prob-S}
\end{equation}
where $P(x)$ was defined in Eq.~(\ref{eq:P-def}). Throughout the paper we shall
also use the tunneling amplitude
\begin{equation}
T \equiv e^{-S} = \exp\left[-\int_{a_2}^{a_3} |P(x)|\, dx \right] ,
\label{eq:T-def}
\end{equation}
so that Eq.~(\ref{eq:prob-P}) can be written simply as $\mathcal{P} \sim T^2$.
The single quantity $S$ ---equivalently $T$--- thus controls both the tunneling
probability and, as we shall see in Secs.~\ref{sec:bc4} and~\ref{sec:bc1}, the
relative weight of the different branches of the wave function.

It should be emphasized that, while $S$ is a property of the potential alone,
Eq.~(\ref{eq:prob-P}) is in general a \emph{partial} width rather than the total
probability for the universe to leave the confined state. Region~(1) is classically
forbidden as well, and the barrier separating the well from the origin has its
own penetration factor $e^{-2J_1}$, with
\begin{equation}
J_1 \equiv \int_{0}^{a_1} |P(x)|\, dx \, .
\label{eq:J1-def}
\end{equation}
Treating the origin as an open decay channel, the confined state is a resonance
with two channels and its total width is the sum of the two partial ones, so that
the fraction of the decay that proceeds into the expanding branch is
\begin{equation}
\frac{\Gamma_{\rm exp}}{\Gamma_{\rm exp}+\Gamma_{\rm col}}
= \frac{1}{1 + e^{2(S-J_1)}} \, .
\label{eq:branching}
\end{equation}
Equation~(\ref{eq:prob-P}) is therefore the total decay probability precisely when
$J_1 > S$, that is, when the inner barrier is the less transparent of the two. We
adopt this as the guiding requirement of the present work and devote
Sec.~\ref{sec:channels} to determining where in parameter space it holds. Note
that both channels share the same attempt frequency, the period of the classical
oscillation in the well, which cancels in the ratio~(\ref{eq:branching}): the
comparison is thus independent of any definition of time, unlike the individual
rates.

It should be kept in mind that a small value of $\mathcal{P}$ is not by itself an
objection to the scenario. The Wheeler--DeWitt equation provides no normalized
measure, so an exponentially suppressed $\mathcal{P}$ carries no implication that
the transition is rare in any frequentist sense; the same is true of creation from
nothing, where the corresponding weight is likewise exponentially small, and the
definition of probability in quantum cosmology is not in fact free of ambiguities
of this kind, with no generally accepted procedure for extracting probabilities
from the wave function of the universe \cite{Vilenkin:1988yd, Halliwell:2002bh}.
We shall not attempt to settle this issue. What is meaningful, and what we shall
use, is the comparison of $\mathcal{P}$ with the weight of competing channels
available to the same state, which is the object of Sec.~\ref{sec:collapse}:
ratios between barrier penetration factors computed in the same way for the two
barriers of the same potential, for which the ambiguity in the overall
normalization cancels. The estimate~(\ref{eq:prob-P}) is the standard
semiclassical one used in the tunneling approach
\cite{Vilenkin:1987kf, Mithani:2011en}, and is adequate here because the relevant
object is the exponentially small leakage of a quasi-stationary state confined in
region~(2), which is precisely what $e^{-2S}$ measures. A rate per unit time can
also be assigned to it, since a semiclassical time is available in the
classically allowed region; we return to this in Sec.~\ref{sec:lifetime}, and
to the normalization point in Sec.~\ref{sec:bc1}, where the same quantity
reappears as the imaginary part of a quantization condition.

\section{Analytic Tunneling Probability for Barriers of Equal Height}
\label{sec:equal}

We now specialize to the case in which the bound~(\ref{eq:V0-bound}) is saturated,
$V_0 = \sqrt{3}/(\kappa a_0^2)$ with $a_0 = (2C^2)^{-1/6}$, for which the whole
calculation can be carried out analytically. In this case
$\dot\phi_\star = \sqrt{2/3}$ and $a_\star = a_0$ in Eq.~(\ref{eq:constanteC}),
and we obtain $C^2 = 1/(2a_0^6)$, so
that the energy density and the minisuperspace potential of the tachyon field
become
\begin{equation}
\rho_{\rm tach}(a) = \frac{\sqrt{3}}{\kappa a_{0}^{2}}\,
\frac{\sqrt{2 a_{0}^{6} + a^{6}}}{a^{3}} \, ,
\qquad
U_{\rm tach}(a) = \left(\frac{12 \pi^{2}}{\kappa}\right)^{2} a^{2}
\left(1 - \frac{\sqrt{2 a_{0}^{6} + a^{6}}}{\sqrt{3}\, a_{0}^{2}\, a}\right) .
\label{eq:U-tuned}
\end{equation}
One checks directly that $U_{\rm tach}(a_0) = U'_{\rm tach}(a_0) = 0$ and
$U''_{\rm tach}(a_0) = -576\,\pi^4/\kappa^2 < 0$, so that $a_0$ is a degenerate
maximum of $U_{\rm tach}$ touching the axis, as required.

\subsection{Emergent universe with tachyon field and Casimir energy}
\label{sec:equal-casimir}

Adding the Casimir contribution to the energy density,
\begin{equation}
\rho(a) = \frac{\sqrt{3}}{\kappa a_{0}^{2}}\,
\frac{\sqrt{2 a_{0}^{6} + a^{6}}}{a^{3}} - \frac{D}{a^4} \, ,
\end{equation}
and using the general result~(\ref{eq:U-shift}), the effective potential of the
model becomes
\begin{equation}
U(a) = \left( \frac{12\pi^2}{\kappa} \right)^{2} a^2
\left( 1 - \frac{\sqrt{2 a_{0}^{6} + a^{6}}}{\sqrt{3}\, a_{0}^{2}\, a}
+ \frac{\kappa D}{3 a^2} \right)
= U_{\rm tach}(a) + \frac{48\pi^4 D}{\kappa} \, .
\label{eq:U-equal}
\end{equation}
Because the shift is exactly constant, the potential~(\ref{eq:U-equal})
satisfies
\begin{equation}
U(a \to 0) = U(a_0) = \frac{48 \pi^4 D}{\kappa} \, ,
\label{eq:equal-heights}
\end{equation}
that is, the inner barrier~(1) and the outer barrier~(3) have exactly the same
height, fixed solely by the Casimir strength $D$. This is the ``equal-height''
configuration referred to in the title of this section, and it is the reason why
the present case admits a closed-form treatment.

Expanding the potential around $a_0$,
\begin{equation}
U(a) = U(a_0) + \frac{1}{2} U''(a_0)\,(a-a_0)^{2} + \mathcal{O}\!\left((a-a_0)^3\right),
\end{equation}
and using $U(a_0) = 48\pi^4 D/\kappa$ and $U''(a_0) = -576\pi^4/\kappa^2$, we
obtain the parabolic barrier
\begin{equation}
U(a) \simeq \frac{48\pi^4 D}{\kappa} - \frac{288 \pi^4}{\kappa^2} (a-a_0)^2 \, ,
\label{eq:U-parabolic}
\end{equation}
whose zeros are the turning points
\begin{equation}
a_{\pm} = a_0 \pm \sqrt{\frac{D \kappa}{6}} \, ,
\label{eq:turning-points}
\end{equation}
to be identified with $a_2$ and $a_3$. The approximation is controlled by the
dimensionless ratio $\sqrt{D\kappa}/a_0$, and is therefore accurate as long as
the barrier is narrow compared with $a_0$, $\sqrt{D\kappa} \ll a_0$.

Inserting Eq.~(\ref{eq:U-parabolic}) into Eqs.~(\ref{eq:prob-P})
and~(\ref{eq:prob-S}), the barrier integral is elementary,
\begin{equation}
S = \int_{a_-}^{a_+} \sqrt{U(a)}\, da
= \frac{\pi}{2}\,\frac{U(a_0)}{\sqrt{288\,\pi^4/\kappa^2}}
= \sqrt{2}\, \pi^3 D \, ,
\label{eq:S-equal}
\end{equation}
a result whose accuracy is readily assessed: evaluating the
integral~(\ref{eq:prob-S}) numerically with the exact
potential~(\ref{eq:U-equal}) for $a_0 = 11$ and $D = 3$ (units $\kappa = 1$)
gives $S_{\rm num} = 132.2$, against $S_{\rm parab} = 3\sqrt{2}\pi^3 = 131.6$, a
relative error of $0.5\%$ growing quadratically with $\sqrt{D\kappa}/a_0$. From
Eq.~(\ref{eq:S-equal}) the tunneling probability follows,
\begin{equation}
\mathcal{P} \sim \exp\left[-2\sqrt{2}\, \pi^3 D\right] .
\label{eq:P-equal}
\end{equation}

Result~(\ref{eq:P-equal}) has two notable features. First, the dependence on
$\kappa$ and on $a_0$ cancels identically: in the equal-height configuration the
tunneling probability is governed by the dimensionless Casimir strength $D$
alone, and is independent both of the gravitational coupling and of the size of
the configuration from which the universe emerges. Second, since
$2\sqrt{2}\pi^3 \simeq 87.7$, the exponent is large unless $D$ is small, so that
the escape from the confined state is strongly suppressed for a sizeable Casimir
contribution, in agreement with the stabilizing role of the Casimir term reported
in Ref.~\cite{Mithani:2014toa}.

\begin{figure}[h]
    \begin{center}
    \includegraphics[width=0.85\linewidth]{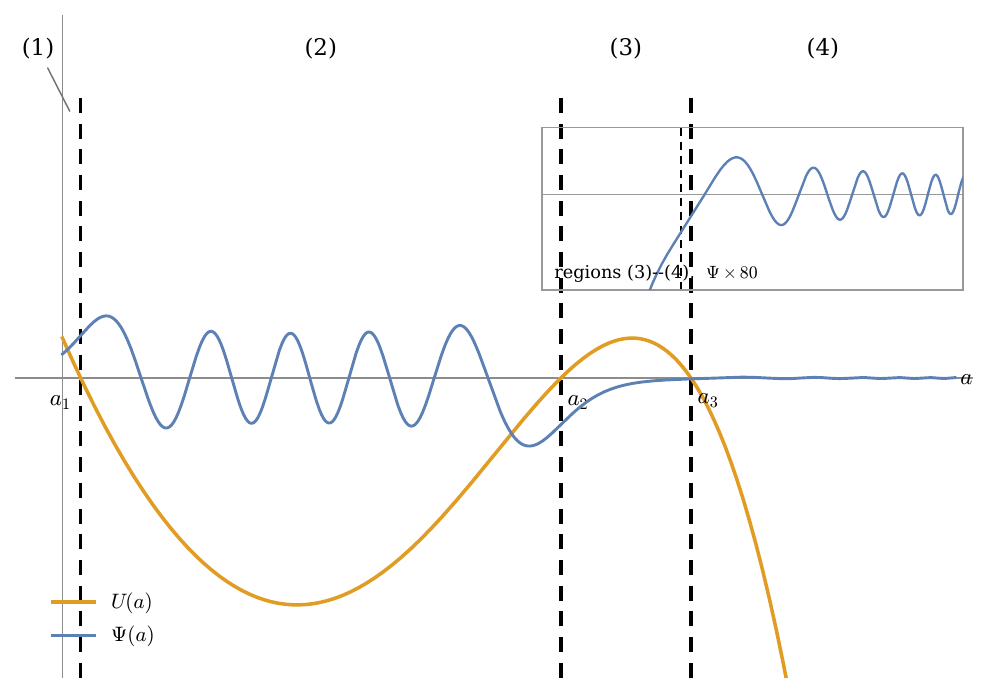}
    \caption{Wave function of the universe in the equal-height configuration,
    Eq.~(\ref{eq:U-equal}), for which the inner barrier and the outer barrier
    reach the same height, Eq.~(\ref{eq:equal-heights}). The curve is a
    numerical solution of Eq.~(\ref{eq:wdw-full}), integrated outwards from the
    origin with the decaying boundary condition~(\ref{eq:bc1}) and tuned to a
    resonance, so that the relative amplitudes between regions are those
    predicted by the equation; the overall normalization is arbitrary and the
    vertical scale of $\Psi$ is unrelated to that of $U$. Here $a_0 = 1.019$,
    $C = 0.668$, $V_0 = 1.667$ and $D = 0.0779$ in units $\kappa = 1$, giving
    $a_1 = 0.033$, $a_2 = 0.892$, $a_3 = 1.125$, $J_1 = 0.41$ and $S = 3.47$.
    Note that $J_1 < S$: in the equal-height configuration the inner barrier is
    the more transparent one, as discussed in Sec.~\ref{sec:collapse}. The inset
    magnifies regions~(3) and~(4).}
    \label{fig:wf-equalheight}
    \end{center}
\end{figure}

We conclude that there exists a finite, non-zero probability for a non-static
universe to emerge, by quantum tunneling, from the pre-existing confined state. The corresponding wave function is displayed in
Fig.~\ref{fig:wf-equalheight}. This conclusion is subject to two qualifications,
which are the subject of the next section: the escape into the expanding branch
must be compared with the competing decay towards the origin, and the
equal-height configuration turns out not to be representative of the model as a
whole.

\section{Competing Channels and the Viability of the Scenario}
\label{sec:channels}

The result of the previous section establishes that escape into an expanding
phase is possible, but not that it is the channel through which the confined
universe actually decays.
As anticipated in Sec.~\ref{sec:wkb}, region~(1) is classically forbidden as well,
and the same semiclassical reasoning that produced Eq.~(\ref{eq:P-equal}) applies
to it, with $S$ replaced by the barrier integral $J_1$ of
Eq.~(\ref{eq:J1-def}). We now compare the two channels and determine where in
parameter space the escape into expansion is the dominant one.

We stress that we impose no boundary condition at the origin in this section. The
comparison below treats $a = 0$ as an open decay channel, which is the
conservative reading, and asks for which parameters the expansion nevertheless
wins. The answer is a condition on the potential alone, $J_1 > S$, which we shall
adopt as a viability requirement for the scenario; where it holds, the tunneling
probability~(\ref{eq:prob-P}) is the total decay probability and the conclusions
of this work do not rest on any assumption about the behaviour of $\Psi$ at the
origin. The complementary point of view, in which the wave function is required
to decay as $a \to 0$, is taken up in Sec.~\ref{sec:bc1}.

\subsection{Transparency of the inner barrier}
\label{sec:collapse}

What makes the comparison necessary is that the inner barrier is penetrable as
well: tunneling through it carries the universe towards $a = 0$, the analogue of
the transition that renders the simple harmonic universe unstable
\cite{Mithani:2011en} --- with the difference that there $a = 0$ is a classical
turning point whereas here it is not, as discussed in Sec.~\ref{sec:origin}. The
fate of the confined state therefore depends on the relative transparency of the
two barriers.

Which of the two channels dominates is decided by the ratio $J_1/S$, and this
depends only on the \emph{shape} of the potential: writing the scale factor in
units of $a_0 = (2C^2)^{-1/6}$, the potential reduces to
\begin{equation}
\frac{U}{(12\pi^2/\kappa)^2 a_0^2} = w(x;\lambda,d) \, ,
\qquad
w = x^2 + d - \sqrt{\frac{2}{3}}\, \lambda\, x \sqrt{1 + \frac{x^6}{2}} \, ,
\label{eq:w-dimensionless}
\end{equation}
with $x = a/a_0$ and the two dimensionless combinations
\begin{equation}
\lambda \equiv \frac{V_0}{V_0^{\rm crit}} = \frac{\kappa V_0 a_0^2}{\sqrt{3}} \, ,
\qquad
d \equiv \frac{\kappa D}{3 a_0^2} \, ,
\label{eq:rho-d}
\end{equation}
where $V_0^{\rm crit}$ is the right-hand side of Eq.~(\ref{eq:V0-bound}). Every
barrier integral is $12\pi^2 a_0^2/\kappa$ times a function of $(\lambda,d)$ alone,
so that $J_1/S$ is independent of the overall scale and both the existence
condition~(\ref{eq:existence}) and the comparison of channels can be displayed in
a single plane.

\subsection{Where each channel dominates}
\label{sec:collapse-general}

The relative height of the two barriers is fixed by $\lambda$ alone. That of the
inner one is $U(0) = 48\pi^4 D/\kappa$ irrespective of the tachyon parameters,
since the Casimir shift is constant and $U_{\rm tach}(0) = 0$, while the outer one
reaches $U(0) + (12\pi^2/\kappa)^2 W_{\rm tach}(a_{\rm max})$. The two coincide
only at $W_{\rm tach}(a_{\rm max}) = 0$, that is at $\lambda = 1$, the tuned case of
Sec.~\ref{sec:equal}. For $\lambda < 1$ the outer barrier is the higher of the two;
for $\lambda > 1$, where the tachyon barrier is submerged and the Casimir energy has
to raise it back above the axis, the outer barrier is the \emph{lower} one, and it
becomes low and narrow as $d$ approaches the lower edge of the
window~(\ref{eq:existence}). In that corner of parameter space $S$ is small while
$J_1$, which grows as $D^{3/2}$, is large, and the comparison can be expected to
turn in favour of the expanding channel.

\begin{figure}[h]
    \begin{center}
    \includegraphics[width=0.85\linewidth]{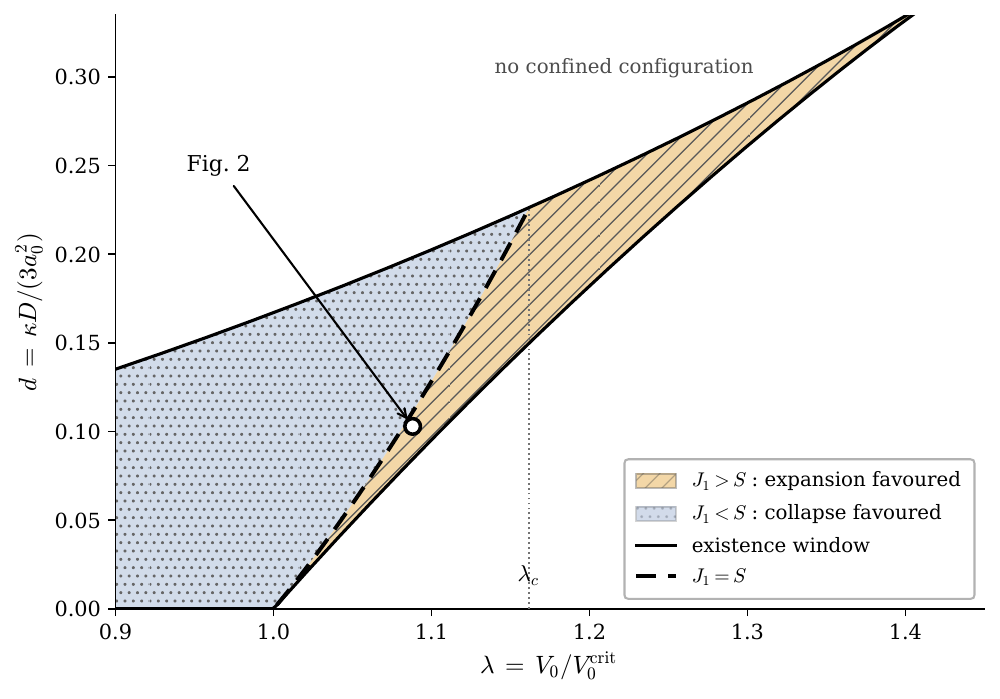}
    \caption{Parameter space of the model in the dimensionless variables
    $\lambda = V_0/V_0^{\rm crit}$ and $d = \kappa D/(3a_0^2)$ of
    Eq.~(\ref{eq:rho-d}), in which the analysis is universal. The shaded area is
    the existence window~(\ref{eq:existence}), inside which the potential has the
    four-region structure of Fig.~\ref{fig:potential-casimir}; it closes at
    $\lambda_{\max} = 1.4284$. The dashed line is the locus $J_1 = S$, separating the
    region in which the escape into the expanding branch dominates (lower band)
    from the one in which collapse towards the origin would dominate (upper
    band). The equal-height configuration of Sec.~\ref{sec:equal} is the vertical
    line $\lambda = 1$, which lies entirely in the unfavourable band, whereas for
    $\lambda > \lambda_c = 1.1618$ the favourable band fills the whole window. The
    circle marks the parameters of Fig.~\ref{fig:potential-casimir}.}
    \label{fig:parameter-space}
    \end{center}
\end{figure}

The result is shown in Fig.~\ref{fig:parameter-space}. Three features stand out.
First, in the equal-height case $\lambda = 1$ one has $J_1 < S$ for every admissible
$d$: the configuration singled out by its analytic tractability is precisely the
least favourable one. Second, as soon as $\lambda$ exceeds unity a band opens in
which $J_1 > S$ and the escape into the expanding branch is the dominant channel;
the band widens with $\lambda$ and, beyond
\begin{equation}
\lambda_c = 1.1618 \, ,
\end{equation}
it fills the entire existence window, so that collapse is subdominant for every
admissible Casimir strength. Third, the window itself closes at
$\lambda_{\max} = 1.4284$, beyond which no confined configuration exists at all. The
parameters of Fig.~\ref{fig:potential-casimir} lie inside it, with $J_1 = 227.1$
against $S = 177.3$, so that expansion is favoured over collapse by
$e^{2(J_1 - S)} \sim 10^{43}$.

\begin{figure}[h]
    \begin{center}
    \includegraphics[width=0.85\linewidth]{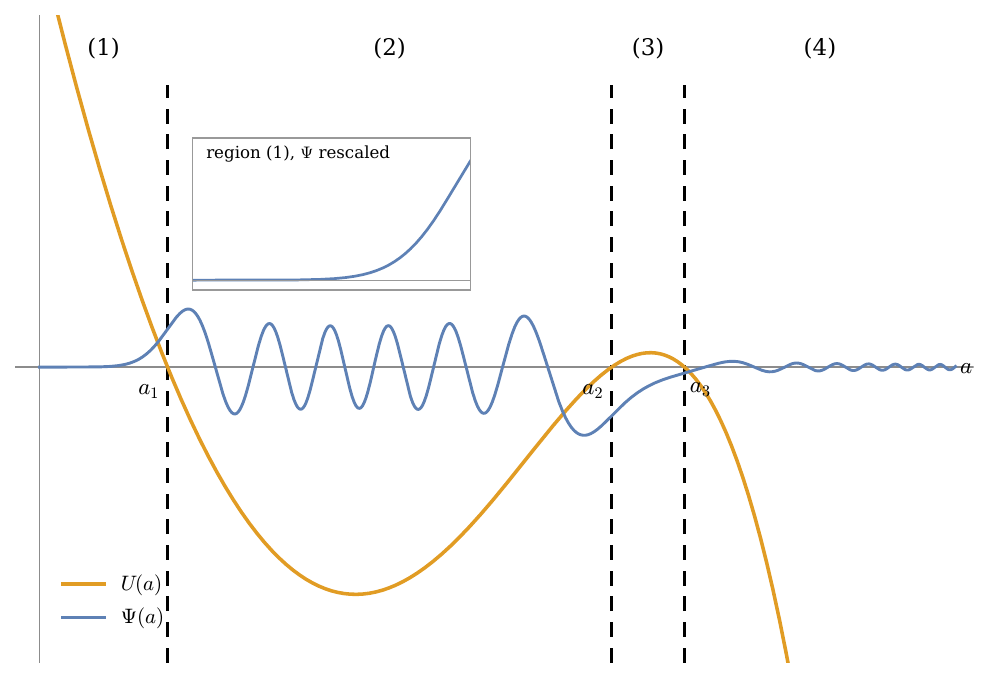}
    \caption{Wave function of the universe for parameters in the favourable band,
    $\lambda = 1.15$, obtained by numerical integration of Eq.~(\ref{eq:wdw-full})
    with the decaying boundary condition~(\ref{eq:bc1}) imposed at the origin and
    tuned to a resonance. The vertical scale of $\Psi$ is arbitrary and unrelated
    to that of $U$; only the ratios between regions are fixed by the equation.
    Here $J_1 = 12.0$ and $S = 1.6$: the inner barrier is much the less
    transparent of the two, and correspondingly the wave function is
    indistinguishable from zero throughout region~(1), rising only in the
    immediate neighbourhood of $a_1$ ---the inset magnifies that region--- while
    it propagates freely beyond $a_3$. Parameters, in units $\kappa = 1$:
    $C = 0.2201$, $V_0 = 0.9148$ and $D = 0.9445$, giving $a_1 = 0.286$,
    $a_2 = 1.280$ and $a_3 = 1.444$.}
    \label{fig:wf-regimes}
    \end{center}
\end{figure}

The condition $J_1 > S$ is thus a genuine restriction, excluding the tuned
configuration of Sec.~\ref{sec:equal}, but one satisfied comfortably on an open
region of parameter space. Its significance is best appreciated through the
branching ratio~(\ref{eq:branching}). Deep inside the favourable band the second
channel is negligible and the two-channel treatment collapses onto the
one-channel result: for the parameters of Fig.~\ref{fig:wf-regimes},
$e^{2(S-J_1)} \simeq 8\times 10^{-10}$, so that essentially every universe expands
and the total width agrees with $e^{-2S}$. In the equal-height configuration, by
contrast, $e^{2(S-J_1)} \simeq 460$: only about one universe in five hundred would
expand, and Eq.~(\ref{eq:prob-P}) would not be the quantity of interest. The
viability condition is therefore not an accessory restriction but the statement
that the semiclassical tunneling probability of Sec.~\ref{sec:wkb} is the
physically relevant one.

It is worth recording how demanding this requirement is. Since the shape of the
potential is controlled by $(\lambda, d)$ alone and the condition $J_1 > S$ is a
condition on that shape, while $d = \kappa D /(3 a_0^2)$, requiring the
configuration to lie in the favourable band bounds the Casimir strength from
below,
\begin{equation}
D \;\gtrsim\; \frac{3\, d_{\min}(\lambda)\, a_0^2}{\kappa} \, ,
\label{eq:D-bound}
\end{equation}
with $d_{\min}$ the lower edge of the window in Fig.~\ref{fig:parameter-space}.
The Casimir energy must therefore grow as the square of the scale $a_0$ of the
configuration, or equivalently
\begin{equation}
a_0 \;\lesssim\; \left[ \frac{\kappa D}{3\, d_{\min}(\lambda)} \right]^{1/2} ,
\label{eq:a0-bound}
\end{equation}
so that for a given field content there is a largest emergent universe compatible
with the scenario.

This is less restrictive than it may appear: comparing the Casimir term of
Eq.~(\ref{eq:U-cas}) with the corresponding expression of Graham \emph{et al.}
\cite{Graham:2014pca}, $D$ grows with the number $N$ of fields contributing
to the vacuum energy, $D \sim N$ up to factors of order unity that depend on the
field content, and
Eq.~(\ref{eq:a0-bound}) reproduces their observation that the Casimir energy
comes to dominate at $a \sim \sqrt{\kappa N}$. For $D$ of order unity per field,
Eq.~(\ref{eq:a0-bound}) gives $a_0$ of a few Planck lengths, the range
used in Figs.~\ref{fig:wf-equalheight} and~\ref{fig:wf-regimes}. Since $J_1/S$
depends on the shape alone, this ratio is independent of $N$: the field content
fixes the scale of the configuration but not the regime, so the favourable band
is equally accessible for any field content.

\subsection{On the meaning of the boundary at \texorpdfstring{$a = 0$}{a=0}}
\label{sec:origin}

A remark is in order concerning the $a = 0$ boundary of minisuperspace itself,
which distinguishes the present situation from creation from nothing.

The point is that $a = 0$ is not a turning point here. In the tunneling proposal
the effective potential vanishes at the origin, $U(0) = 0$, so that
$|P(0)| = 0$ and the Euclidean solution closes off smoothly: the instanton is a
regular compact geometry, and it is this regularity that gives ``nothing'' its
meaning. In our model $U(0) = 48\pi^4 D/\kappa \neq 0$, hence
$|P(0)| \neq 0$. Equivalently, the Euclidean Friedmann equation gives
$(da/d\tau)^2 = 1 - (\kappa/3) a^2 \rho \to +\infty$ as $a \to 0$, because
$a^2 \rho_{\rm cas} \sim -D/a^2$ diverges, so no regular Euclidean geometry
terminates at the origin. This is the same feature encountered by Guth and
Vilenkin in the toroidal case, where the Casimir contribution likewise renders
the creation instantons singular, with an initial state of divergent
energy \cite{Guth:2025tor}. There it obstructs the
interpretation of the process as creation from nothing; here it does not obstruct
anything, precisely because the universe is not required to originate at $a = 0$
in the first place.
The origin lies strictly inside a classically forbidden
region rather than at its edge, and there is no classically allowed region beyond
it into which the wave function could propagate. Consequently the estimate
$e^{-2J_1}$ of Sec.~\ref{sec:collapse} measures the amplitude for the wave
function to reach the boundary of minisuperspace, not a transition rate into
another branch, and whether that amplitude should be interpreted as the
disappearance of the universe requires a separate physical input about the nature
of the $a = 0$ boundary.

\section{Wave Function in Analytic Form}
\label{sec:airy}

Away from the turning points, the WKB solutions of the Wheeler--DeWitt
equation~(\ref{eq:wdw}) are
\begin{equation}
\Psi(a)\big|_{U<0} = \frac{A_1}{\sqrt{|P(a)|}}
\cos\left( \int |P(x)|\, dx - \alpha \right)
+ \frac{B_1}{\sqrt{|P(a)|}} \sin\left( \int |P(x)|\, dx - \beta \right) ,
\end{equation}
\begin{equation}
\Psi(a)\big|_{U>0} = \frac{A_2}{\sqrt{|P(a)|}} \exp\left( \int |P(x)|\, dx \right)
+ \frac{B_2}{\sqrt{|P(a)|}} \exp\left( -\int |P(x)|\, dx \right) ,
\end{equation}
with $P(a) = \sqrt{-U(a)}$ as in Eq.~(\ref{eq:P-def}): oscillatory in the
classically allowed regions~(2) and~(4), and exponential under the
barriers~(1) and~(3).

Near a turning point the standard WKB approximation breaks down, because
$|P(a)| \to 0$ and the prefactor $|P|^{-1/2}$ diverges. In a neighbourhood of a
simple zero of $U$ the potential can be linearized, and
Eq.~(\ref{eq:wdw}) reduces to the Airy equation; the solution is therefore a
linear combination of the Airy functions $\mathrm{Ai}(u)$ and $\mathrm{Bi}(u)$,
whose asymptotic behaviours
\begin{eqnarray}
&&\mathrm{Ai}(u) \xrightarrow[u\to+\infty]{}
\frac{1}{2\sqrt{\pi}}\, \frac{1}{u^{1/4}}\, e^{-\frac{2}{3} u^{3/2}} ,
\label{eq:airy1}\\
&&\mathrm{Ai}(u) \xrightarrow[u\to-\infty]{}
\frac{1}{\sqrt{\pi}}\, \frac{1}{|u|^{1/4}}
\cos\left( \frac{2}{3} |u|^{3/2} - \frac{\pi}{4} \right) ,
\label{eq:airy2}\\
&&\mathrm{Bi}(u) \xrightarrow[u\to+\infty]{}
\frac{1}{\sqrt{\pi}}\, \frac{1}{u^{1/4}}\, e^{\frac{2}{3} u^{3/2}} ,
\label{eq:airy3}\\
&&\mathrm{Bi}(u) \xrightarrow[u\to-\infty]{}
-\frac{1}{\sqrt{\pi}}\, \frac{1}{|u|^{1/4}}
\sin\left( \frac{2}{3} |u|^{3/2} - \frac{\pi}{4} \right) ,
\label{eq:airy4}
\end{eqnarray}
match onto the WKB forms far from the turning point. This matching procedure
follows the classical treatment of Refs.~\cite{BenderOrszag1978, Olver1997},
which provide the rigorous derivation of the WKB--Airy connection formulas.

Explicitly, for a turning point $a_\ast$ with the barrier on the left and the
allowed region on the right, Eqs.~(\ref{eq:airy1})--(\ref{eq:airy4}) give the
connection formulas
\begin{eqnarray}
\frac{1}{\sqrt{|P|}}\, e^{-\int_a^{a_\ast} |P|\, dx}
&\longleftrightarrow&
\frac{2}{\sqrt{|P|}} \cos\left( \int_{a_\ast}^{a} |P|\, dx - \frac{\pi}{4}\right) ,
\label{eq:conn1}\\
\frac{1}{\sqrt{|P|}}\, e^{+\int_a^{a_\ast} |P|\, dx}
&\longleftrightarrow&
-\frac{1}{\sqrt{|P|}} \sin\left( \int_{a_\ast}^{a} |P|\, dx - \frac{\pi}{4}\right) ,
\label{eq:conn2}
\end{eqnarray}
and the mirror-image relations hold at a turning point with the allowed region on
the left and the barrier on the right, with $\int_{a_\ast}^{a}$ replaced by
$\int_{a}^{a_\ast}$ throughout. Equations~(\ref{eq:conn1})
and~(\ref{eq:conn2}) are the only technical input needed in
Secs.~\ref{sec:bc4} and~\ref{sec:bc1}.

A remark on the use of these relations is in order, since connection formulas
are often stated as one-way rules \cite{FromanFroman1965, BerryMount1972},
whereas both directions of Eqs.~(\ref{eq:conn1})--(\ref{eq:conn2}) are used
below. This is justified because they are read off from the asymptotics of a
single Airy function rather than obtained by matching two independent WKB
solutions, so both directions hold at the accuracy retained; the only caveat is
one of precision, not of direction, and is discussed in
Appendix~\ref{app:connection}.

It is often convenient to write the oscillatory solution in exponential form,
\begin{eqnarray}
\Psi(a)\big|_{U<0} &=& \frac{A_1}{\sqrt{|P(a)|}}
\exp\left[ i\left(\int |P(x)|\, dx - \frac{\pi}{4}\right) \right]
\nonumber\\
&&+ \frac{B_1}{\sqrt{|P(a)|}}
\exp\left[ -i\left(\int |P(x)|\, dx - \frac{\pi}{4}\right) \right] ,
\end{eqnarray}
in which the two terms represent, respectively, a contracting and an expanding
branch of the semiclassical universe. The numerical solution of the full
Wheeler--DeWitt equation~(\ref{eq:wdw-full}) is shown in
Fig.~\ref{fig:wf-regimes}, and reproduces the expected behaviour: oscillations in
regions~(2) and~(4), exponential suppression under the barriers, and a reduction
in amplitude across the outer barrier controlled by $T$.

\section{Boundary Conditions: Outgoing Wave in Region (4)}
\label{sec:bc4}

We now impose boundary conditions and construct the wave function of the
Universe explicitly. Following the spirit of the tunneling proposal
\cite{Vilenkin:1987kf}, we require that in the asymptotic region~(4) there is
only an outgoing (expanding) wave,
\begin{equation}
\Psi^{(4)}(a_3 < a) = \frac{A}{\sqrt{|P(a)|}}
\exp\left\{ -i \left[ \int_{a_3}^{a} |P(x)|\, dx - \frac{\pi}{4} \right] \right\} ,
\label{eq:bc4}
\end{equation}
which describes a universe that expands and never returns. In this section
this is the \emph{only} condition imposed; the behaviour in region~(1) is then a
prediction, and we shall find that it generically contains a branch that grows as
$a \to 0$. The complementary situation, in which a condition is imposed in
region~(1) as well, is analyzed in Sec.~\ref{sec:bc1}.

Writing Eq.~(\ref{eq:bc4}) in trigonometric form,
\begin{equation}
\Psi^{(4)}(a_3 < a) = \frac{A}{\sqrt{|P(a)|}} \left[
\cos \left(\int_{a_3}^a |P(x)|\, dx - \frac{\pi}{4}\right)
- i \sin\left(\int_{a_3}^a |P(x)|\, dx - \frac{\pi}{4}\right) \right] ,
\end{equation}
and applying the connection formulas~(\ref{eq:conn1})--(\ref{eq:conn2}) at the
turning point $a_3$, we obtain the wave function under the outer barrier,
\begin{equation}
\Psi^{(3)}(a_2 < a < a_3) = \frac{B}{\sqrt{|P(a)|}}
\left[ -\frac{i}{2}\, e^{-\int_a^{a_3} |P(x)|\, dx}
+ e^{\int_a^{a_3} |P(x)|\, dx} \right] ,
\qquad B \equiv i A \, ,
\label{eq:psi3-a}
\end{equation}
where the constant $B$ has been introduced to keep the subsequent expressions
compact. Note that the coefficient of the growing branch is larger than that of
the decaying one, as expected for a barrier that is being traversed from the left.

In order to propagate the solution to region~(2) it is convenient to refer the
exponents to the turning point $a_2$ rather than $a_3$, using
\begin{equation}
e^{\mp\int_a^{a_3} |P(x)|\, dx}
= e^{\mp\left(\int_{a_2}^{a_3} |P(x)|\, dx - \int_{a_2}^{a} |P(x)|\, dx \right)}
= T^{\pm 1}\, e^{\pm\int_{a_2}^{a} |P(x)|\, dx} \, ,
\end{equation}
with $T = e^{-S}$ the tunneling amplitude of Eq.~(\ref{eq:T-def}). Equation
(\ref{eq:psi3-a}) then reads
\begin{equation}
\Psi^{(3)}(a_2 < a < a_3) = \frac{B}{\sqrt{|P(a)|}} \left(
T^{-1} e^{-\int_{a_2}^a |P(x)|\, dx}
- \frac{i}{2}\, T\, e^{\int_{a_2}^a |P(x)|\, dx} \right) .
\label{eq:psi3-b}
\end{equation}
Applying now the connection formulas at $a_2$ (allowed region on the left,
barrier on the right) gives the wave function inside the well,
\begin{eqnarray}
\Psi^{(2)}(a_1 < a < a_2)
&=& \frac{B}{\sqrt{|P(a)|}} \left\{ \frac{2}{T}
\cos \left( \int_a^{a_2} |P(x)|\, dx - \frac{\pi}{4}\right)
\right. \nonumber \\
&& \left. \qquad\qquad
+ \frac{i T}{2} \sin\left(\int_{a}^{a_2} |P(x)|\, dx - \frac{\pi}{4}\right) \right\} .
\label{eq:psi2-trig}
\end{eqnarray}
Equivalently, in exponential form,
\begin{eqnarray}
\Psi^{(2)}(a_1 < a < a_2)
&=& \frac{B}{\sqrt{|P(a)|}} \left\{ \left[\frac{4 + T^2}{4 T}\right]
e^{ i\left(\int_a^{a_2} |P(x)|\, dx - \frac{\pi}{4}\right)}
\right. \nonumber \\
&& \left. \qquad\qquad
+ \left[\frac{4 - T^2}{4 T}\right]
e^{-i\left(\int_a^{a_2} |P(x)|\, dx - \frac{\pi}{4}\right)} \right\} .
\label{eq:psi2-exp}
\end{eqnarray}
The two coefficients in Eq.~(\ref{eq:psi2-exp}) differ by
$\mathcal{O}(T^2) = \mathcal{O}(\mathcal{P})$, i.e.\ by the tunneling
probability: to leading order the wave function in the well is a standing wave,
and the small imbalance between the ingoing and outgoing branches is precisely
the leakage into region~(4).

To reach region~(1) we refer the phase to the turning point $a_1$, writing
$\int_a^{a_2} |P|\, dx = J - \int_{a_1}^{a} |P|\, dx$ with
\begin{equation}
J \equiv \int_{a_1}^{a_2} |P(x)|\, dx \, ,
\qquad
C_1 \equiv \cos J \, , \qquad C_2 \equiv \sin J \, ,
\label{eq:J-def}
\end{equation}
so that Eq.~(\ref{eq:psi2-trig}) becomes
\begin{eqnarray}
\Psi^{(2)}(a_1 < a < a_2)
&=& \frac{B}{\sqrt{|P(a)|}} \left\{ \left[\frac{4 C_1 + i T^2 C_2}{2 T}\right]
\cos\left(\int_{a_1}^a |P(x)|\, dx + \frac{\pi}{4}\right)
\right. \nonumber \\
&& \left. \qquad\qquad
+ \left[\frac{4 C_2 - i T^2 C_1}{2 T}\right]
\sin\left(\int_{a_1}^a |P(x)|\, dx + \frac{\pi}{4}\right) \right\} .
\end{eqnarray}
Finally, using the connection formulas~(\ref{eq:conn1})--(\ref{eq:conn2}) at
$a_1$ we obtain the wave function under the inner barrier. Collecting the
results, the wave function of the Universe in the four regions is
\begin{eqnarray}
\Psi^{(1)}(0 < a < a_1) &=& \frac{B}{\sqrt{|P(a)|}}
\left\{\left[\frac{4 C_1 + i T^2 C_2}{2 T}\right]
e^{+\int_a^{a_1} |P(x)|\, dx} \right.\nonumber\\
&& \left. \qquad\qquad
+ \left[\frac{4 C_2 - i T^2 C_1}{4 T}\right]
e^{-\int_a^{a_1} |P(x)|\, dx} \right\} ,
\label{eq:sol1g}
\end{eqnarray}
\begin{eqnarray}
\Psi^{(2)}(a_1 < a < a_2) &=& \frac{B}{\sqrt{|P(a)|}}
\left\{ \left[\frac{4 + T^2}{4 T}\right]
e^{ i\left(\int_a^{a_2} |P(x)|\, dx - \frac{\pi}{4}\right)}
\right.\nonumber\\
&& \left. \qquad\qquad
+ \left[\frac{4 - T^2}{4 T}\right]
e^{-i\left(\int_a^{a_2} |P(x)|\, dx - \frac{\pi}{4}\right)} \right\} ,
\label{eq:sol2g}
\end{eqnarray}
\begin{equation}
\Psi^{(3)}(a_2 < a < a_3) = \frac{B}{\sqrt{|P(a)|}} \left(
T^{-1} e^{-\int_{a_2}^a |P(x)|\, dx}
- \frac{i}{2} T\, e^{\int_{a_2}^a |P(x)|\, dx} \right) ,
\label{eq:sol3g}
\end{equation}
\begin{equation}
\Psi^{(4)}(a_3 < a) = \frac{A}{\sqrt{|P(a)|}}
\exp\left\{ -i \left[ \int_{a_3}^{a} |P(x)|\, dx - \frac{\pi}{4} \right] \right\} ,
\label{eq:sol4g}
\end{equation}
with
\begin{equation}
T = e^{-\int_{a_2}^{a_3} |P(x)|\, dx} \, ,
\qquad
C_1 = \cos J \, , \qquad C_2 = \sin J \, ,
\qquad B = i A \, .
\end{equation}

Two features of this solution should be emphasized. First, the coefficients of
Eq.~(\ref{eq:sol1g}) show that, for generic values of the parameters, the wave
function contains a branch that \emph{grows} as $a \to 0$, since
$\int_a^{a_1}|P|\, dx$ increases as $a$ decreases. Second, the amplitude of that
growing branch is proportional to $4C_1 + i T^2 C_2$, which vanishes for a
discrete set of values of $J$. In other words, imposing in addition that the wave
function decay as $a \to 0$ selects particular configurations of the
model. This is exactly the calculation carried out in the next section, where the
same condition is derived independently.

\section{Boundary Conditions in Region (1): A Quantization Condition}
\label{sec:bc1}

The results of the preceding sections did not require any assumption about the
behaviour of $\Psi$ at the origin: in the favourable band the escape into the
expanding branch dominates whatever is assumed there. In this section we explore
what follows if one \emph{does} adopt, as an additional requirement, that the wave function decay as $a \to 0$.

We therefore impose boundary conditions at both ends of minisuperspace, following
the treatment of Ref.~\cite{Mithani_2015}. In region~(1) we require that only the
decaying exponential survives as $a \to 0$,
\begin{equation}
\Psi^{(1)}(0 < a < a_1) = \frac{A}{\sqrt{|P(a)|}}
\exp\left( - \int_{a}^{a_1} |P(x)|\, dx \right) ,
\label{eq:bc1}
\end{equation}
while in region~(4) we keep the outgoing condition \cite{Mithani_2015},
\begin{equation}
\Psi^{(4)}(a_3 < a) = \frac{B}{\sqrt{|P(a)|}}
\exp\left\{ -i \left[ \int_{a_3}^{a} |P(x)|\, dx - \frac{\pi}{4} \right] \right\} .
\label{eq:bc4-bis}
\end{equation}
Since the second-order equation~(\ref{eq:wdw}) admits only two integration
constants, imposing conditions at both ends over-determines the problem, and a
consistency relation between the parameters of the model must follow. We now
derive it.

The present treatment parallels that of Ref.~\cite{Mithani_2015}, with the two
ends of minisuperspace interchanged. There the escape channel is the collapse
towards $a = 0$: an outgoing wave is imposed at small $a$, while at large $a$,
where the potential grows without bound, the wave function is required to decay
under the barrier; together the two conditions yield a quantization condition,
and the decay rate is recovered by retaining the outgoing condition alone. Here
the escape channel is the expansion at large $a$ and the roles are reversed:
Eq.~(\ref{eq:bc4-bis}) is the outgoing condition, Eq.~(\ref{eq:bc1}) the decay
under the Casimir barrier at the origin, and Sec.~\ref{sec:bc4} retained the
former alone. The consistency relation derived below is the counterpart of
theirs.

It is worth being explicit about the physical content of Eq.~(\ref{eq:bc1}). The
retained solution is a real exponential, whereas the outgoing
wave~(\ref{eq:bc4-bis}) is necessarily complex; since a real solution of
Eq.~(\ref{eq:wdw}) remains real everywhere, the two requirements are strictly
incompatible, and this is the origin of the imaginary part of the consistency
condition derived below. The state so described leaks outwards and not inwards,
the collapse channel being closed by fiat rather than by the potential; in the
favourable band of Sec.~\ref{sec:channels} this makes no practical difference,
since the inner channel is negligible there in any case. Decay at the origin is
not, however, a universally preferred behaviour: in the tunneling proposal the
opposite is required, the wave function growing towards $a = 0$ to encode the tunneling of the universe from $a = 0$.
What distinguishes the present model is the structure of the potential rather than a choice of convention: in the creation
from nothing of
Refs.~\cite{Vilenkin1982CreationOU, Vilenkin:1984dy, Vilenkin:1987kf} one has
$U(0) = 0$, so that $|P(0)| = 0$ and the growing branch represents flux entering
from the origin, whereas here $U(0) \neq 0$ and the origin is an interior
point of region~(1), where a growing branch would accumulate amplitude at a
configuration the universe cannot reach --- the feature already discussed in
Sec.~\ref{sec:origin}.

Equation~(\ref{eq:bc1}) does not follow from the outgoing
condition~(\ref{eq:bc4-bis}): the
wave function obtained in Sec.~\ref{sec:bc4} generically contains the branch that
grows as $a \to 0$, so that suppressing it is an independent requirement, and its
price is the quantization condition~(\ref{eq:J-solution}).

Finally, the condition should be distinguished from the stronger one,
$\Psi(0) = 0$, of DeWitt type. The solution retained in Eq.~(\ref{eq:sol1p2}) does
not vanish at $a = 0$ but approaches the finite value $\propto e^{-J_1}$; imposing
$\Psi(0) = 0$ instead would require admixing the growing branch with relative
weight $e^{-2J_1}$. When $J_1 \gg 1$ that weight is comparable to the intrinsic
accuracy of the semiclassical connection formulas of Sec.~\ref{sec:airy}, so that
the two prescriptions are indistinguishable within the WKB approximation and lead
to the same condition~(\ref{eq:J-solution}). This is one more respect in which the
favourable band of Sec.~\ref{sec:channels} is the comfortable regime; in the
equal-height configuration, where $J_1 = 0.41$ for the parameters of
Fig.~\ref{fig:wf-equalheight}, the two prescriptions describe appreciably
different states and separating them would require going beyond the approximation
employed here.

\subsection{Semiclassical solutions}
\label{sec:bc1-semi}

Starting from Eq.~(\ref{eq:bc4-bis}) and applying the connection
formulas~(\ref{eq:conn1})--(\ref{eq:conn2}) at $a_3$, the wave function under the
outer barrier is
\begin{equation}
\Psi^{(3)}(a_2 < a < a_3) = \frac{B}{\sqrt{|P(a)|}} \left[
\frac{1}{2}\, e^{- \int_a^{a_3} |P(x)|\, dx}
+ i\, e^{\int_a^{a_3} |P(x)|\, dx} \right] ,
\label{eq:psi3-c}
\end{equation}
which, referred to the turning point $a_2$, becomes
\begin{equation}
\Psi^{(3)}(a_2 < a < a_3) = \frac{B}{\sqrt{|P(a)|}} \left[
\frac{T}{2}\, e^{\int_{a_2}^a |P(x)|\, dx}
+ \frac{i}{T}\, e^{-\int_{a_2}^a |P(x)|\, dx} \right] .
\label{eq:psi3-d}
\end{equation}
Propagating across $a_2$ into the well and writing the result in exponential
form, we find
\begin{eqnarray}
\Psi^{(2)}_{>}(a_1 < a < a_2)
&=& \frac{B}{\sqrt{|P(a)|}} \left\{
\frac{4 + T^2}{4T}\, e^{iJ}\, e^{-i\left(\int_{a_1}^a |P(x)|\, dx - \frac{\pi}{4}\right)}
\right. \nonumber\\
&& \left. \qquad\qquad
- \frac{4 - T^2}{4T}\, e^{-iJ}\, e^{i\left(\int_{a_1}^a |P(x)|\, dx - \frac{\pi}{4}\right)}
\right\} ,
\label{eq:psi2-from4}
\end{eqnarray}
where $J$ was defined in Eq.~(\ref{eq:J-def}). On the other hand, starting from
the condition~(\ref{eq:bc1}) in region~(1) and using
Eq.~(\ref{eq:conn1}) at $a_1$, the wave function in the well is
\begin{eqnarray}
\Psi^{(2)}_{<}(a_1 < a < a_2)
&=& \frac{2A}{\sqrt{|P(a)|}}
\cos\left( \int_{a_1}^a |P(x)|\, dx - \frac{\pi}{4}\right)
\nonumber\\
&=& \frac{A}{\sqrt{|P(a)|}} \left[
e^{ i\left( \int_{a_1}^{a} |P(x)|\, dx - \frac{\pi}{4} \right)}
+ e^{-i\left( \int_{a_1}^{a} |P(x)|\, dx - \frac{\pi}{4} \right)} \right] .
\label{eq:psi2-from1}
\end{eqnarray}

\subsection{Consistency condition}
\label{sec:bc1-cond}

Equations~(\ref{eq:psi2-from4}) and~(\ref{eq:psi2-from1}) must describe the same
wave function in region~(2). Matching the coefficients of the two independent
exponentials yields the pair of relations
\begin{equation}
A = \frac{B}{4T}\left(4 + T^2\right) e^{iJ} \, ,
\label{eq:A1}
\end{equation}
\begin{equation}
A = -\frac{B}{4T}\left(4 - T^2\right) e^{-iJ} \, ,
\label{eq:A2}
\end{equation}
whose compatibility requires
\begin{equation}
e^{2iJ} = -\, \frac{4 - T^2}{4 + T^2} \, ,
\label{eq:quantization}
\end{equation}
and therefore
\begin{equation}
J = \int_{a_1}^{a_2} |P(x)|\, dx
= \left( n + \frac{1}{2} \right) \pi
- \frac{i}{2} \ln \left( \frac{4 - T^2}{4 + T^2} \right) ,
\qquad n \in \mathbb{Z} \, .
\label{eq:J-solution}
\end{equation}
Using Eq.~(\ref{eq:J-solution}) in Eq.~(\ref{eq:A1}), the relation between the
amplitudes takes the compact form
\begin{equation}
e^{iJ} = (-1)^n\, i \,\sqrt{\frac{4 - T^2}{4 + T^2}} \, ,
\qquad
A = (-1)^n\, \frac{i B}{4T} \sqrt{16 - T^4} \, .
\label{eq:A-final}
\end{equation}
In the semiclassical regime $T \ll 1$ this gives $|A| \simeq |B|/T$: the
amplitude of the wave function trapped in the well exceeds the amplitude of the
outgoing wave by a factor $T^{-1}$, which is the standard signature of a
barrier-confined state slowly leaking to infinity.

Equation~(\ref{eq:J-solution}) deserves a careful reading. For a real potential
the integral $J$ is manifestly real, whereas the right-hand side of
Eq.~(\ref{eq:J-solution}) has a non-vanishing imaginary part; strictly speaking,
therefore, the two boundary conditions~(\ref{eq:bc1}) and~(\ref{eq:bc4-bis})
cannot be satisfied simultaneously. This is not a defect of the model but the
familiar statement that a state confined by a barrier of finite width is not
stationary but \emph{quasi-stationary}, and Eq.~(\ref{eq:J-solution}) should be
read in the standard resonance sense. Its real part,
\begin{equation}
\mathrm{Re}\, J = \int_{a_1}^{a_2} |P(x)|\, dx
= \left( n + \frac{1}{2} \right) \pi \, ,
\label{eq:bohr-sommerfeld}
\end{equation}
is a Bohr--Sommerfeld condition which, since the Wheeler--DeWitt equation is a
constraint and carries no energy eigenvalue, does not quantize an energy but
rather imposes a condition on the parameters of the model themselves. In the
dimensionless variables~(\ref{eq:rho-d}) the model has two shape parameters
$(\lambda, d)$ and one scale, which we take to be $a_0$; the barrier and well integrals all
factorize as $12\pi^2 a_0^2/\kappa$ times a function of the shape alone, so that
$J = 12 \pi^2 a_0^2\, \tilde{J}(\lambda,d)/\kappa$ and Eq.~(\ref{eq:bohr-sommerfeld})
becomes
\begin{equation}
a_0^{(n)} = \left[ \frac{\kappa\left(n + \tfrac{1}{2}\right)}{12 \pi\, \tilde{J}(\lambda,d)}
\right]^{1/2} \; \propto \; \sqrt{n + \tfrac{1}{2}} \, ,
\qquad
D_n = \frac{3 d}{\kappa}\, \big(a_0^{(n)}\big)^2 \; \propto \; n + \tfrac{1}{2} \, .
\label{eq:a0-quantized}
\end{equation}
The shape of the potential is thus left free within the continuous region allowed
by Eqs.~(\ref{eq:existence}) and~(\ref{eq:V0-bound}), while the overall
\emph{scale} of the configuration is quantized. Since every length in the problem
---the turning points and the amplitude of the classical oscillation--- is a
fixed multiple of $a_0$ once the shape is chosen, quantizing $a_0$ quantizes all
of them at once: the admissible oscillating universes form a discrete ladder whose
sizes grow as $\sqrt{n+1/2}$, with the Casimir strength quantized in step, the
ground state $n = 0$ setting a minimum size of order the Planck length for shape
parameters of order unity. The integer $n$ is the number of nodes of $\Psi$ in the well; it labels the members of the ladder rather than a tower of states in a
single potential.

Since the ratio $J_1/S$ depends on the shape alone, the regime identified in
Sec.~\ref{sec:channels} is the same for every member of a given ladder: the
viability condition and the quantization condition act on complementary parts of
the parameter space and can be imposed simultaneously without tension.

The imaginary part of $J$, on the other hand, is
exponentially small and directly related to the tunneling probability: expanding
Eq.~(\ref{eq:J-solution}) for $T \ll 1$,
\begin{equation}
\mathrm{Im}\, J = \frac{T^2}{4} + \mathcal{O}(T^6)
= \frac{e^{-2S}}{4} + \mathcal{O}(T^6)
\sim \frac{\mathcal{P}}{4} \, ,
\label{eq:width}
\end{equation}
with $S$ and $\mathcal{P}$ given by Eqs.~(\ref{eq:prob-S})
and~(\ref{eq:prob-P}). The discrete levels~(\ref{eq:bohr-sommerfeld}) therefore
acquire an exponentially small width, equal to the probability that the universe
escapes from region~(2) into the expanding region~(4). This provides an
independent, purely quantum-mechanical derivation of the tunneling estimate of
Sec.~\ref{sec:wkb}, and shows that the two calculations measure the same physical
quantity. Had the origin been treated as an open channel instead, the same
argument would have given the sum of the two partial widths,
$\mathrm{Im}\, J \simeq (e^{-2S} + e^{-2J_1})/4$; in the favourable band the
second term is negligible and Eq.~(\ref{eq:width}) is recovered unchanged, which
is the statement, in the language of resonance widths, of the branching
ratio~(\ref{eq:branching}).

The quantization condition~(\ref{eq:a0-quantized}) treats $D$ as a free
parameter, on the same footing as $V_0$ and $C$. Since $D$ is instead
fixed by the field content, holding that content fixed converts it from a statement about
the scale of the configuration into one about its shape, restricting the
admissible shapes to a one-parameter family for each $n$.

It is instructive to check the consistency of the present section with
Sec.~\ref{sec:bc4}, where no condition was imposed at the origin. There, the
coefficient of the branch of $\Psi^{(1)}$ that grows as $a \to 0$ was found to be
proportional to $4 C_1 + i T^2 C_2$, see Eq.~(\ref{eq:sol1g}). Demanding that
this branch be absent, which is precisely the content of the boundary
condition~(\ref{eq:bc1}), gives
\begin{equation}
4 \cos J + i T^2 \sin J = 0
\qquad \Longleftrightarrow \qquad
\tan J = \frac{4 i}{T^2} \, ,
\end{equation}
and a short computation shows that this is identical to
Eq.~(\ref{eq:quantization}). The two sections thus provide independent
derivations of the same condition.

\subsection{Summary of the solution}
\label{sec:bc1-summary}

\begin{figure}[!t]
    \begin{center}
    \includegraphics[scale=0.86]{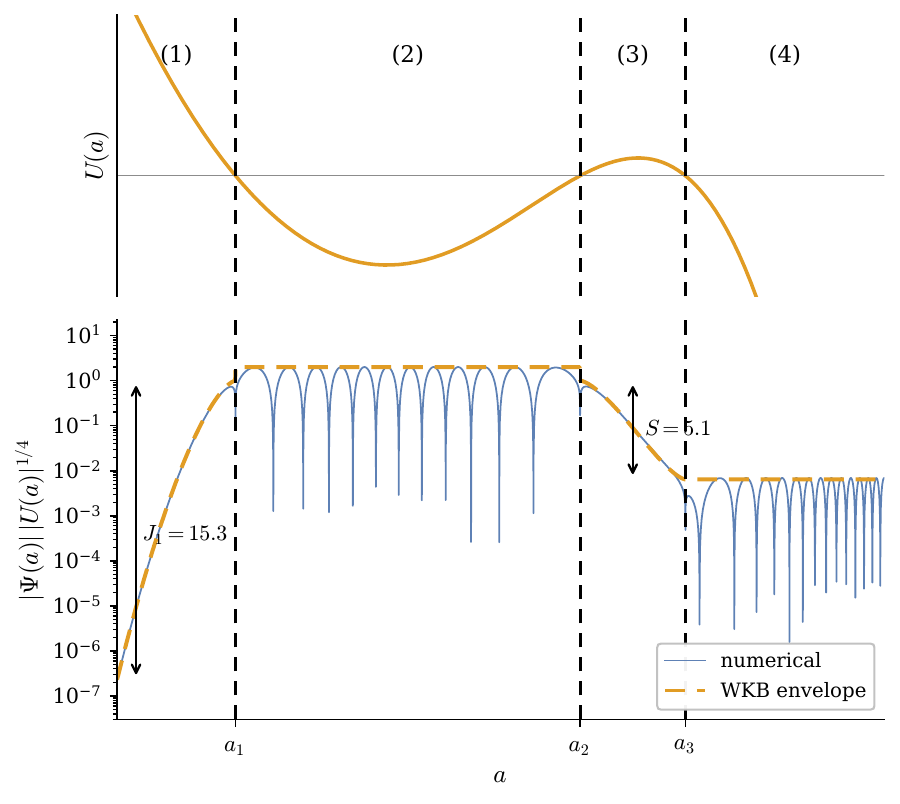}
    \caption{Numerical verification of the semiclassical wave function. Upper
    panel: the effective potential~(\ref{eq:U-full}), with the four regions of
    Sec.~\ref{sec:casimir}. Lower panel: the wave function in the reduced
    variable $|\Psi|\,|U|^{1/4}$, in which the classically allowed regions appear
    as plateaus and the two barriers as exponential runs of total height $J_1$
    and $S$ respectively, indicated by the vertical arrows. The solid line is the
    numerical solution of Eq.~(\ref{eq:wdw-full}), integrated outwards from the
    origin with the decaying boundary condition~(\ref{eq:bc1}) and tuned to the
    eleventh resonance; the dashed line is the analytic envelope of
    Eqs.~(\ref{eq:sol1p2})--(\ref{eq:sol4p2}). Here $C = 0.1788$, $V_0 = 0.7966$
    and $D = 1.1501$ in units $\kappa = 1$, corresponding to $\lambda = 1.15$ and
    giving $a_1 = 0.333$, $a_2 = 1.301$, $a_3 = 1.597$, $J_1 = 15.28$ and
    $S = 5.05$. Since $J_1 > S$, these parameters lie in the favourable band of
    Fig.~\ref{fig:parameter-space}.}
    \label{fig:wf-log}
    \end{center}
\end{figure}

Collecting the results of this section, the wave function of the Universe reads
\begin{equation}
\Psi^{(1)}(0 < a < a_1) = \frac{A}{\sqrt{|P(a)|}}
\exp\left[ -\int_a^{a_1} |P(x)|\, dx \right] ,
\label{eq:sol1p2}
\end{equation}
\begin{equation}
\Psi^{(2)}(a_1 < a < a_2) = \frac{2A}{\sqrt{|P(a)|}}
\cos\left( \int_{a_1}^a |P(x)|\, dx - \frac{\pi}{4} \right) ,
\label{eq:sol2p2}
\end{equation}
\begin{equation}
\Psi^{(3)}(a_2 < a < a_3) = \frac{B}{\sqrt{|P(a)|}} \left[
\frac{T}{2}\, e^{+\int_{a_2}^a |P(x)|\, dx}
+ \frac{i}{T}\, e^{-\int_{a_2}^a |P(x)|\, dx} \right] ,
\label{eq:sol3p2}
\end{equation}
\begin{equation}
\Psi^{(4)}(a_3 < a) = \frac{B}{\sqrt{|P(a)|}}
\exp\left[ -i\int_{a_3}^a |P(x)|\, dx + i \frac{\pi}{4} \right] ,
\label{eq:sol4p2}
\end{equation}
with the amplitudes related by Eq.~(\ref{eq:A-final}) and the parameters of the
model constrained by Eq.~(\ref{eq:J-solution}). The behaviour described by
Eqs.~(\ref{eq:sol1p2})--(\ref{eq:sol4p2}) is the one displayed in
Figs.~\ref{fig:wf-equalheight} and~\ref{fig:wf-regimes}: a wave function that
decays towards the origin, oscillates with large amplitude in the well, is
suppressed by a factor $T$ across the outer barrier,
and finally propagates outwards in the expanding region.

A quantitative check of Eqs.~(\ref{eq:sol1p2})--(\ref{eq:sol4p2}) is presented in
Fig.~\ref{fig:wf-log}, where they are compared with a direct numerical
integration of the Wheeler--DeWitt equation~(\ref{eq:wdw-full}). The comparison
is most transparent in the reduced variable $|\Psi(a)|\,|U(a)|^{1/4}$, which
removes the semiclassical prefactor $|P|^{-1/2}$: in this variable the
classically allowed regions become plateaus of constant amplitude, while the
forbidden ones become exponential runs whose total heights are precisely $J_1$
and $S$. The parameters have been chosen so that $S = 5.05$, a value large enough
for the semiclassical treatment to apply and small enough for the calculation to
be feasible: locating the resonance numerically requires cancelling the growing
branch under the outer barrier to a relative accuracy $e^{-2S}$, which in double
precision restricts the procedure to $S \lesssim 18$. The analytic envelope
reproduces the numerical solution to better than $2\%$ away from the turning
points, degrading to about $10\%$ in their immediate neighbourhood, which is the
accuracy expected of the connection formulas of Sec.~\ref{sec:airy}.

\section{Lifetime of the Confined State}
\label{sec:lifetime}

The width obtained in Sec.~\ref{sec:bc1} is a dimensionless number, and turning it into a rate requires a clock. The model supplies its own: region~(2) is
classically allowed, so the phase of $\Psi$ there defines a semiclassical time
that coincides with the cosmic time of the classical solution oscillating between
$a_1$ and $a_2$, whose period is
\begin{equation}
T_{\rm osc} = \frac{24 \pi^2}{\kappa} \int_{a_1}^{a_2} \frac{a \, da}{|P(a)|} \, .
\label{eq:Tosc}
\end{equation}
No additional degree of freedom is needed for this: the oscillating universe is
its own clock, and the escape rate follows in the standard semiclassical form
\begin{equation}
\Gamma \;\simeq\; \frac{e^{-2S}}{T_{\rm osc}} \, ,
\label{eq:Gamma}
\end{equation}
an attempt frequency times a barrier penetration factor, exactly as for alpha
decay. This is consistent with the width obtained in Sec.~\ref{sec:bc1}: the
standard relation between the imaginary part of the phase integral and the decay
rate, $\mathrm{Im}\, J = \Gamma\, T_{\rm osc}/4$, returns Eq.~(\ref{eq:width})
exactly, so that the two calculations agree including the numerical factor. As
noted in Sec.~\ref{sec:wkb}, the same attempt frequency governs both channels,
so it cancels in the branching ratio~(\ref{eq:branching}) and does not enter the
comparison of Sec.~\ref{sec:channels}, unlike the individual rates.

To estimate the size of $\tau = \Gamma^{-1}$ we take as an example the tuned
configuration of Sec.~\ref{sec:equal}, the only one for which $S$ is known in
closed form. There $T_{\rm osc} \propto a_0$ at fixed shape, since
Eq.~(\ref{eq:Tosc}) is homogeneous of degree one in $a_0$ once written in the
dimensionless variable $x = a/a_0$, while $S$ is independent of $a_0$,
Eq.~(\ref{eq:S-equal}), so that the lifetime scales as
\begin{equation}
\tau \;\sim\; a_0\, e^{2\sqrt{2}\pi^3 D} \, ,
\label{eq:lifetime}
\end{equation}
the size of the configuration setting the overall scale while the Casimir
strength controls the lifetime exponentially. The numbers are large: for
$a_0 = 11$ and $D = 3$ in units $\kappa = 1$ ---a scale of some $55$ Planck
lengths--- one finds $T_{\rm osc} \simeq 245\, t_{\rm P}$ and
$\tau \simeq 10^{117}\, t_{\rm P}$, which exceeds the present age of the Universe
by more than fifty orders of magnitude. Reducing the Casimir strength to
$D = 0.5$ at the same scale brings the lifetime down to
$\tau \simeq 3\times10^{21}\, t_{\rm P}$, still far above any cosmological time.

The tuned case is used here because Eq.~(\ref{eq:lifetime}) is then available in
closed form, $S$ having to be evaluated numerically for any other shape. It lies
outside the favourable band, $\lambda = 1$ giving $J_1 < S$, but the estimate is
representative: taking the same scale $a_0 = 11$ inside the
band, at $\lambda = 1.25$ and $d = 0.2293$, one finds
$T_{\rm osc} \simeq 276\, t_{\rm P}$ and $\tau \simeq 10^{121}\, t_{\rm P}$, of the
same order. The confined state is thus not eternal, but within the favourable
band its decay is remote by any practical standard.

\section{Conclusion and Final Remarks}
\label{sec:conclusions}

In this work we have studied the quantum creation of an expanding universe from
a pre-existing classical state that oscillates about an Einstein static
configuration. The model is a closed FRW cosmology dominated by a tachyonic
field together with a Casimir energy density. The Casimir term shifts the minisuperspace potential by a positive constant, Eq.~(\ref{eq:U-shift}), and generates an inner
barrier, so that the scale factor is classically confined to a region of
strictly positive size bounded by two barriers; in dimensionless variables the
whole parameter space reduces to the plane of Fig.~\ref{fig:parameter-space}.
Quantizing the model by means of the Wheeler--DeWitt equation, we constructed the
wave function analytically in each region using the WKB approximation and Airy
functions, and found it to reproduce a direct numerical integration to better
than $2\%$ away from the turning points, Fig.~\ref{fig:wf-log}.

We then showed that, with an outgoing-wave condition in the expanding region, the
universe has a finite, non-zero probability of escaping its confinement by
quantum tunneling into an expanding phase; for barriers of equal height this
probability follows in closed form, $\mathcal{P} \sim \exp(-2\sqrt{2}\pi^3 D)$,
Eq.~(\ref{eq:P-equal}), independent of the gravitational coupling and of the
size of the configuration. Comparing this escape with the competing collapse
towards $a = 0$, we found that the former dominates on an open band of parameter
space, $J_1 > S$, by some forty orders of magnitude for the parameters of
Fig.~\ref{fig:potential-casimir}, while the equal-height configuration lies
outside it. We adopted $J_1 > S$ as a viability condition; within it the tunneling probability is essentially the total decay rate, Eq.~(\ref{eq:branching}), and the condition requires the Casimir strength to grow as the square of the size of the configuration, Eq.~(\ref{eq:D-bound}), so that, for a given field content, the size of a viable emergent universe is bounded from above.

Requiring in addition that the wave function decay towards the origin quantizes
the overall scale of the configuration, $a_0^{(n)} \propto \sqrt{n+1/2}$,
Eq.~(\ref{eq:a0-quantized}), with $n$ the number of nodes of $\Psi$ in the well,
while the imaginary part of the same condition reproduces the tunneling
probability, Eq.~(\ref{eq:width}). Since the viability condition constrains only
the shape of the potential and the quantization condition only its scale, the
two can be imposed simultaneously. The confined state is therefore not
stationary but a long-lived resonance, whose lifetime within the favourable band
exceeds the present age of the Universe by tens of orders of magnitude.

Taken together, these results show that a closed universe oscillating about the
Einstein static configuration can leave its confined phase by quantum tunneling
of the scale factor itself into an expanding phase. This exit is a semiclassical
quantum-gravitational effect, in contrast with previous realizations in which the
emergent phase ends through the quantum tunneling of a matter scalar field on a
classical gravitational background \cite{Labrana:2011np, Labrana:2018bkw}. A
related quantum-gravitational exit, from a static initial state within a
scale-invariant two-measure theory, has been studied in
Ref.~\cite{Guendelman:2026tis}. The present mechanism is closer in spirit to
Vilenkin's tunneling proposal, but the universe tunnels from a pre-existing classical state rather than from nothing and, within the favourable band, towards expansion rather than, as in the instability identified by Mithani and Vilenkin \cite{Mithani:2011en, Mithani:2014jva}, towards the singularity at $a = 0$.

In future work, it would be interesting to study the conditions required for an inflationary period to follow the tunneling event; such a phase would be preceded by a period of super-inflation with $\dot{H} > 0$, similar to those studied in Refs.~\cite{Labrana:2013oca, Labrana:2016jmm, Rios:2016trs}. A further extension would be to include an additional scalar field playing the role of a ``clock''. A semiclassical time is already available in the classically allowed region and suffices to convert the width into a decay rate, but a matter clock would be needed for what lies beyond that regime, and to describe the tunneling event itself, where no real semiclassical time can be defined.

\section*{Data Availability Statement}

No new data were created in this study. All results reported here are obtained
either analytically, by numerical integration of the Wheeler--DeWitt
equation~(\ref{eq:wdw-full}), or by numerical quadrature of the phase integrals,
with the parameter values quoted in the
corresponding figure captions, and can be reproduced from the equations and
methods described in the text. The scripts used to generate the figures are
available from the corresponding author upon reasonable request.

\section*{Acknowledgments}

P. L. was partially supported by Direcci\'on de Investigaci\'on y Creaci\'on
Art\'{\i}stica de la Universidad del B\'{\i}o-B\'{\i}o through Grants RE2320212
and GI2310339. P. M. was supported by Direcci\'on de Postgrado
Universidad del B\'{\i}o-B\'{\i}o.

\appendix
\section{Bidirectional use of the WKB--Airy connection formulas}
\label{app:connection}

Connection formulas are often stated as one-way rules
\cite{FromanFroman1965, BerryMount1972}. The difficulty is the asymmetry between
the dominant and the recessive behaviour under a barrier: adding to an
oscillatory solution a small admixture of the branch that grows under the barrier
changes the solution in the allowed region by an amount comparable to the error
already made by the WKB approximation, and is therefore invisible there, while it
eventually dominates once the barrier is entered. Reading a connection formula in
the direction that determines the coefficient of the recessive exponential from
data given in the classically allowed region is thus not controlled by the WKB
approximation alone.

Here, however, Eqs.~(\ref{eq:conn1})--(\ref{eq:conn2}) have not been obtained by matching two independent WKB solutions, but read off from the asymptotics~(\ref{eq:airy1})--(\ref{eq:airy4}) of a single Airy function. Near an
isolated simple turning point the linearized equation admits a uniform
approximation valid on both sides at once, so the two directions of
Eqs.~(\ref{eq:conn1})--(\ref{eq:conn2}) are not two separate statements but one,
and may be used either way at the accuracy retained. The remaining caveat is one
of precision rather than of direction: the coefficient of the recessive branch is
meaningful only to leading order, so a result may be trusted when it depends on
that coefficient at relative order unity, and not when it depends on it at
relative order $e^{-2S}$. This is the case throughout
Secs.~\ref{sec:bc4} and~\ref{sec:bc1}: the large amplitude $\propto i/T$ that
builds up inside the well originates from the connection
$-\sin \leftrightarrow e^{+\int|P|}$ at $a_3$, and is then propagated from the
barrier into the allowed region at $a_2$; both steps run in the direction in which
the dominant branch controls the answer, which is the same structure underlying
the standard semiclassical treatments of resonance widths and of alpha decay.
The width~(\ref{eq:width}) is no exception: although exponentially small compared
with $\mathrm{Re}\, J$, it is the leading contribution to the imaginary part,
fixed by the outgoing flux, and not a correction to a quantity already
determined at lower order.

\newpage
\bibliographystyle{apsrev4-2}
\bibliography{bibliography}

\end{document}